\documentclass[letterpaper]{article} %
\usepackage[preprint]{aaai2027}
\usepackage[hyphens]{url}  %
\usepackage{graphicx} %
\usepackage{natbib}  %
\usepackage{caption} %
\usepackage{algorithm}
\usepackage{algpseudocode}

\algtext*{EndFor}
\algtext*{EndWhile}
\algtext*{EndIf}

\usepackage{newfloat}
\usepackage{listings}
\DeclareCaptionStyle{ruled}{labelfont=normalfont,labelsep=colon,strut=off} %
\floatstyle{ruled}
\newfloat{listing}{tb}{lst}{}
\floatname{listing}{Listing}

\usepackage{booktabs}

\usepackage{multirow}
\usepackage{xspace}
\usepackage{amsmath}
\usepackage{amsthm}
\usepackage{amssymb}
\usepackage{enumitem}
\usepackage{comment}
\newtheorem{proposition}{Proposition}

\usepackage{subcaption}

\title{On the Limitations of Client-Side Backdoor Defenses in Federated Learning}
\author{
    Simon Lachnit,
    Tim Niklas Gruel,
    Ghassan Karame
}
\affiliations{

    Ruhr University Bochum, Germany\\
    simon.lachnit@rub.de, tim.gruel@rub.de, ghassan@karame.org
}

\newcommand{\percentagepoints}{\ensuremath{\%pt.}\xspace}

\newcommand{\mta}{\ensuremath{\mathtt{MTA}}\xspace}

\newcommand{\bda}{\ensuremath{\mathtt{BDA}}\xspace}

\newcommand{\our}{Greedy\xspace}

\newif\ifarxiv
\arxivtrue     %

\NewDocumentCommand{\suppmat}{o}{%
  \IfValueTF{#1}{Appendix~\ref{#1}}{the appendix}\ifarxiv\else{} of the extended version\fi%
}

\newboolean{showcomments}
\setboolean{showcomments}{true}

\newcommand{\subheading}[1]{\vspace{0.5 em}\noindent \textbf{#1}}

\begin{document}

\maketitle

\begin{abstract}
Backdoor attacks in federated learning (FL) have attracted extensive research, yielding an ever-growing landscape of attacks and defenses. The dominant defensive paradigm is server-side aggregation, where the server distinguishes benign from malicious updates via clustering or anomaly detection on submitted updates or model behavior. A less explored but equally powerful class of defenses, client-side defenses, instead has honest clients actively harden the global model they receive and train on.

Supported by theory and extensive experiments, we revisit client-side backdoor defenses in FL to establish a principled understanding of how they differ from server-side defenses in terms of robustness to backdoor attacks. Surprisingly, we find that client-side defenses cannot, and should not, be used standalone: simple model-replacement strategies readily overcome them, since such defenses merely push the global model away from regions containing backdoor optima, which is an effect that model-replacement attacks evade by construction, provided the replacement magnitude is sufficiently high.
On the other hand, we find that client-side and server-side defenses are, to some degree, complementary when combined, since server-side defenses can reject the large update deviations required to circumvent client-side defenses. We nonetheless demonstrate, for the first time, that well-chosen backdoor attack strategies exist that strike a favorable trade-off, improving attack accuracy against the composition of client-side and server-side defenses by up to $65.4\percentagepoints$ compared to state-of-the-art backdoor attacks in FL.

\end{abstract}

\begin{links}
    \link{Code}{https://github.com/RUB-InfSec/limitations_of_client-side_defenses_in_fl} %
\end{links}

\section{Introduction}
\label{sec:introduction}
Federated Learning (FL), introduced by Google in 2017~\cite{mcmahanCommunicationEfficientLearningDeep2017}, is a distributed machine learning paradigm that allows multiple participants to collaboratively train a shared global model without ever exchanging raw training data. FL is particularly well-suited to settings where training data is privacy-sensitive, geographically distributed across clients, and either already labeled or naturally annotated through routine user interactions~\cite{mcmahanCommunicationEfficientLearningDeep2017}. Real-world deployments include Google's mobile keyboard \verb+Gboard+, which uses Horizontal Federated Learning (HFL) to refine next-word prediction~\cite{hardFederatedLearningMobile2019}, as well as the personalization of Apple's voice assistant \verb+Siri+~\cite{paulikFederatedEvaluationTuning2021} and their keyboard application \verb+QuickType+~\cite{appleDesigningPrivacyWWDC192019}.

Beyond its practical utility, the introduction of FL also marked a significant turning point in the threat landscape of machine learning systems, broadening security concerns well beyond classical evasion attacks. While such distributed training offers a degree of data privacy, it also introduces new threats: the typically open and permissionless nature of FL opens the door for malicious participants to, for instance, manipulate their submitted model updates, deliberately deviate from the prescribed training protocol, or implant covert backdoors causing the global model to systematically misclassify inputs containing an adversary-chosen trigger, all without affecting behavior on clean inputs to avoid detection.

Backdoor attacks in FL have been the subject of extensive research, with many attacks and defenses proposed over the years. This has given rise to a classic arms-race dynamic: as new defenses emerge, new adaptive attacks pop up, specifically designed to circumvent them. The dominant paradigm in the defense literature remains server-side aggregation rules, in which the server attempts to distinguish benign from malicious updates---typically through clustering or anomaly detection over the submitted model updates or model behavior. Despite their prevalence, these defenses share a fundamental weakness: under non-IID data distributions, adaptive attackers can craft malicious updates that blend well with benign ones, rendering such detection schemes ineffective.

A less explored but arguably equally promising class of approaches is client-side defenses, in which honest clients actively participate in hardening/repairing the global model they receive and train on. Examples include \textsc{LeadFL}~\cite{zhuLeadFLClientSelfDefense2023}, \textsc{FLIP}~\cite{DBLP:conf/iclr/0002TX0AL0SCM023}, and client-side adversarial training~\cite{DBLP:conf/iclr/MadryMSTV18, DBLP:journals/corr/abs-2012-01791}. These defenses exploit an inherent information asymmetry: honest clients possess rich, diverse, and representative local datasets that malicious clients are unlikely to replicate or anticipate. When the majority of the population is formed by honest clients (as assumed in most FL deployments), this asymmetry gives benign participants an advantage in defending that is not straightforward for adversaries to overcome.%

In this paper, we revisit client-side backdoor defenses in FL with the aim of establishing a principled understanding of how they differ from server-side defenses in countering backdoor attacks. More specifically, we aim to answer the following research questions:
\begin{description}
\item[RQ 1:] Are client-side defenses sufficient on their own?  Does circumventing them require a redesign of backdoor attacks, or merely a different attack strategy? %
\item[RQ 2:] Is the composition of client-side and server-side defenses truly meaningful? Are there principled strategies that inherently allow bypassing such a composition?
\end{description}

Supported by theory and extensive experiments on CIFAR-10, FashionMNIST, and TinyImageNet, our results reveal a striking finding. On the one hand, we show that simple model-replacement strategies, such as those in ~\cite{bagdasaryanHowBackdoorFederated2020}, can readily overcome client-side defenses, achieving performance comparable to dedicated adaptive backdoor attacks on FL. We show that this stems naturally from the fact that client-side defenses rely on pushing the global model away from regions containing backdoor optima, which model-replacement attacks evade by construction provided that the replacement magnitude is sufficiently high. This demonstrates that client-side defenses cannot, and should not, be used standalone.
However, when combined with server-side defenses, we find that these two defensive paradigms are complementary to some degree. While circumventing client-side defenses requires a higher-magnitude update norm, server-side defenses can readily detect and reject such large deviations from the expected update trajectory.

We then propose concrete strategies to carefully calibrate the magnitude of malicious update norms to cleverly navigate this trade-off and reduce the impact of client-side defenses when combined with their server-side counterpart.
More specifically, using Gaussian process-based Bayesian optimization~\cite{DBLP:conf/nips/AmentDEBB23, DBLP:conf/icml/GardnerKZWC14}, we demonstrate that numerous configurations exist that strike a favorable trade-off, improving attack accuracy against the composition of client-side and server-side defenses by, on average, $26.3\percentagepoints$ compared to state-of-the-art attacks, while incurring negligible overhead compared to existing attacks.

\section{Background \& Related Work}
\label{sec:background}

Horizontal Federated Learning (HFL)~\cite{mcmahanCommunicationEfficientLearningDeep2017} lets multiple clients jointly train a shared model without sharing local data. Each round, the server sends the global model to selected clients, which train locally and return updates for aggregation. A common aggregation method, Federated Averaging (FedAvg), computes the next global model by averaging clients' local parameters.

While poisoning attacks are a well-established threat to ML pipelines during training, this threat is particularly acute in HFL due to a fundamental shift in the attacker's capabilities: unlike in centralized settings, a malicious client in HFL can manipulate not only the training data---referred to as data poisoning attacks~\cite{guBadNetsIdentifyingVulnerabilities2017}---but also every aspect of the local training procedure itself, which is referred to as a model poisoning attack~\cite{bagdasaryanHowBackdoorFederated2020}. A common threat model in HFL, therefore, assumes an adversary who has fully compromised a fixed subset of clients and exercises complete control over their data, training procedure, and inbound and outbound communications.

A \textit{backdoor attack} is a specific form of poisoning in which the adversary plants a hidden behavior into the global model, causing it to misclassify any input that carries a particular feature, the \textit{trigger}, as a chosen target class $y_t$, while preserving normal model behavior on all clean inputs~\cite{guBadNetsIdentifyingVulnerabilities2017}. Various trigger designs have been studied in the literature, including semantic triggers~\cite{bagdasaryanHowBackdoorFederated2020}, fixed  triggers~\cite{guBadNetsIdentifyingVulnerabilities2017}, and adaptive triggers~\cite{zhangA3FLAdversariallyAdaptive2023, nguyenIBAIrreversibleBackdoor2023, lyuPoisoningCerberusStealthy2023, fangVulnerabilityBackdoorDefenses2023}.

\subsection{Server-side Defenses against Backdoor Attacks}
\label{sec:server_side_defenses}

Backdoor defenses in HFL are most commonly realized as \emph{server-side aggregation rules}.
Prominent instantiations of this paradigm include outlier removal based on $\ell_2$-norm deviations, e.g., Bulyan~\cite{mhamdiHiddenVulnerabilityDistributed2018} or Krum/MultiKrum~\cite{blanchardMachineLearningAdversaries2017}, detection or re-weighting schemes grounded in cosine similarity, like FoolsGold~\cite{fungLimitationsFederatedLearning2020} or FLTrust~\cite{caoFLTrustByzantinerobustFederated2021}, and methods that scrutinise each model update through the lens of its behavioural characteristics or encoded knowledge, for example FilterFL~\cite{DBLP:conf/ccs/Yang0XCZ0025}, SHERPA~\cite{DBLP:conf/sp/SandeepaSWL24} or AGSD~\cite{DBLP:conf/acsac/0001NKJ24}.

Most of these approaches rest on a shared assumption: malicious updates are distinguishable from benign ones, either in parameter space or through the behavior of the resulting model. Namely, the server, acting as the defender, is presumed capable of detecting such deviations and responding by excluding suspicious updates from aggregation or down-weighting their contribution. Crucially, the server is generally assumed to have no direct access to the clients' local data. Some defenses~\cite{caoFLTrustByzantinerobustFederated2021} relax this assumption by giving the server a small auxiliary dataset. 

\subsection{Client-Side Defenses against Backdoor Attacks}

A complementary category of defenses, referred to as \emph{client-side defenses}, transfers the burden of attack resistance from the server to the honest clients. Under this paradigm, clients replace or augment their standard local training routine with a modified procedure designed to jointly maintain high \mta while suppressing \bda. Popular techniques include incorporating a regularization term into the loss function that steers optimization toward regions of lower loss-landscape curvature~\cite{zhuLeadFLClientSelfDefense2023}, and randomly perturbing parameters that exhibit minimal updates during training in order to eliminate persistent backdoors~\cite{sunFLWBCEnhancingRobustness2021}.

\section{Methodology}

\subsection{Preliminaries and Definitions}

We consider a horizontal federated learning setting comprising a server $\mathcal{S}$ and $N$ clients $C$, partitioned into disjoint sets of benign clients $C_b$ and malicious clients $C_m$ ($C_b \cap C_m = \emptyset$). Each client $c$ holds a private local dataset $\mathcal{D}_c$ of size $n_c$, which is never shared with any other participant. 
Note that malicious clients, being regular participants themselves, hold task-relevant data that is at least partially representative of benign clients' data. 
 The objective is to learn a global model $\theta^*$ that minimizes a weighted combination of the clients' local losses $\ell_c(\cdot)$.

In each round $t$, the server $\mathcal{S}$ selects a subset $C^t \subset C$ of $M$ clients and broadcasts the current global model $\theta^t$ to them. We denote by $C_m^t = C^t \cap C_m$ and $C_b^t = C^t \cap C_b$ the malicious and benign clients participating in round $t$, respectively. Each selected client $c$ trains locally on $\mathcal{D}_c$ and returns an updated model $\theta_c^{t+1}$, which $\mathcal{S}$ combines according to an aggregation rule to produce $\theta^{t+1}$. The most widely used such rule is FedAvg~\cite{mcmahanCommunicationEfficientLearningDeep2017}, which computes a weighted average of the client models proportional to their dataset sizes $n_c$. Optionally, benign clients may employ client-side defenses, and the server may replace FedAvg with a more robust aggregation rule as a server-side defense. 

Here, malicious clients (and rightly so) know the exact client-side defense, since it is part of the training protocol shared with all clients. Moreover, as is standard in prior work (e.g.,~\cite{DBLP:conf/cikm/Yang0NHW24}), malicious clients are assumed to know which server-side defense is deployed, but not necessarily its exact configuration.

\subsection{Main Intuition}
\label{sub:theory}

\begin{figure}[tb]
    \centering
    \begin{subfigure}{0.40\linewidth}
        \centering
        \caption{Baseline (No defense)} 
        \label{fig:visualization_csd_vs_ssd_nodefense}
        \includegraphics[width=\linewidth]{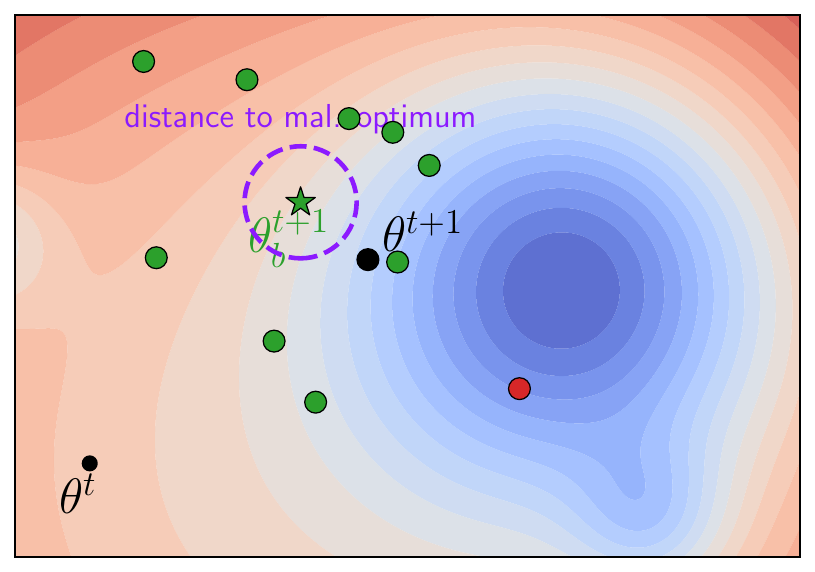}
    \end{subfigure}
    \hfill
    \begin{subfigure}{0.40\linewidth}
        \centering
        \caption{Gap: CSDs vs. SSDs} 
        \label{fig:visualization_csd_vs_ssd_sweet}
        \includegraphics[width=1.0\linewidth]{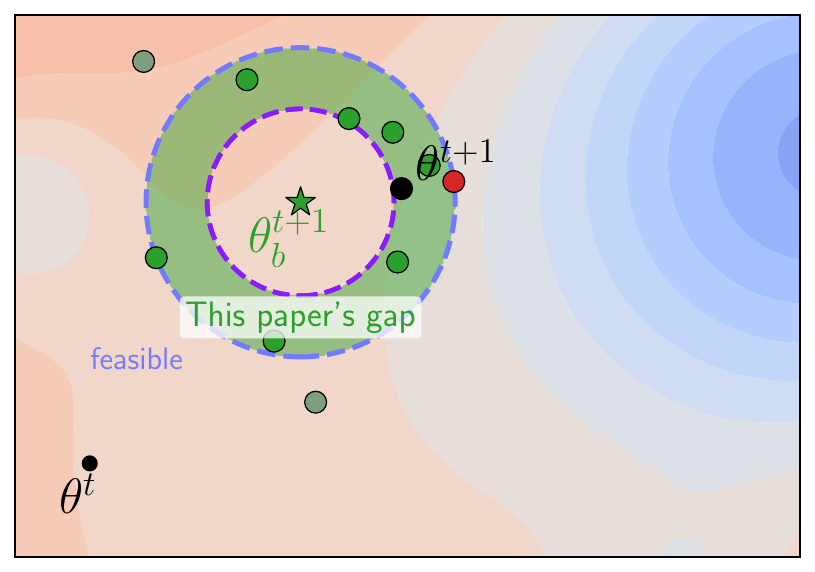}
    \end{subfigure}
    \hfill
    \begin{subfigure}{0.105\linewidth}
        \centering
        \includegraphics[width=1.0\linewidth]{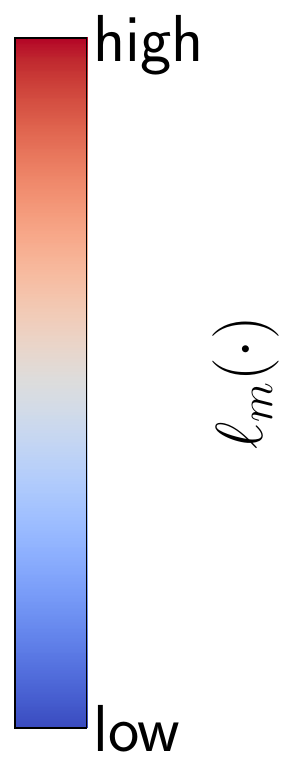}
    \end{subfigure}
    
    \caption{
    SSDs constrain feasible adversarial updates (green circle), while CSDs require larger updates by smoothing the loss landscape $\ell_m(\cdot)$ (purple circle).
    }
    \label{fig:visualization_csd_vs_ssd}
\end{figure}

Since client-side defenses cannot influence model aggregation directly, they mostly aim to steer the global model toward regions of the loss landscape where implanting a backdoor becomes harder, yielding smaller malicious gradients and updates. Proposition~\ref{prop:required_update_magnitude_new} establishes the minimum update norm needed to reduce the loss by a given $\Delta$. Server-side defenses, meanwhile, typically reject updates whose norm exceeds what benign clients submit. 
Yet these two thresholds are not mutually exclusive: Proposition~\ref{prop:csd_and_ssd_still_allows_attacks_new} gives a sufficient condition for an overlap between update norms that both reduce the backdoor loss against client-side defenses and evade rejection by server-side defenses (cf. Figure~\ref{fig:visualization_csd_vs_ssd}), and we verify empirically that realistic server-side defenses typically satisfy it. 
We further instantiate this claim with a concrete greedy strategy (Algorithm~\ref{alg:our_strategy}), evaluated in Section~\ref{sec:results}.

\begin{proposition}
\label{prop:required_update_magnitude_new}
Given a model $\theta$, let $\ell_m(\cdot)$ denote the backdoor loss, $g_{\theta} = \nabla_{\theta}\ell_{m}(\theta)$, and $\lambda_{min,\theta}$ the smallest eigenvalue of $H_\theta = \nabla_{\theta}^2\ell_m(\theta)$.
To decrease the backdoor loss by a given amount $\Delta = \ell_m(\theta) - \ell_m(\theta + \delta) > 0$, the $\ell_2$-norm of the required perturbation $\delta$ is lower-bounded by $\| \delta \|_2 \;\geq\; \frac{2\Delta}{\| g_{\theta} \rvert \rvert_2 + \sqrt{ \| g_{\theta}\|_2^2 - 2\lambda_{min,\theta}\Delta }} =: r(\theta, \Delta)$.
\end{proposition}

\begin{proof}
We first show that a decrease $\Delta$ in the backdoor loss requires a model update $\delta$, whose norm is lower bounded based on the gradient and curvature of $\theta$. Recall that one can approximate the loss landscape around the current model $\theta$ 
for any point $\theta + \delta$ using a second-order Taylor expansion: $\ell_{m}(\theta+\delta) \approx \ell_{m}(\theta) + g_\theta^T \delta + \frac{1}{2}\delta^T H_\theta \delta$. Thus, the decrease in backdoor loss with step $\delta$ is bounded by:
\begin{align}
\Delta = \ell_{m}(\theta)& - \ell_{m}(\theta+\delta) \!\approx\!  - g_\theta^T \delta - \frac{1}{2}\delta^T \!H_\theta \delta \\
\underset{\text{Cauchy-Schwarz}}{\leq}&  \| g_\theta  \|_{2} \cdot \| \delta \|_{2} -\! \frac{1}{2}\delta^T\!H_\theta \delta \\
\underset{\delta^T H_\theta \delta \geq \lambda_{min,\theta} \| \delta \|_2^2}{\leq}&  \| g_\theta  \|_{2} \cdot \| \delta \|_{2}  - \frac{1}{2} \lambda_{min,\theta} \| \delta \|_2^2 =:\Delta_{\theta}(\delta) \label{eq:loss_by_r}
\end{align}
Any $\delta$ achieving the decrease $\Delta$ must therefore satisfy:
\begin{align*}
\| \delta \|_2 &\geq \frac{2\Delta}{\| g_{\theta} \|_2 + \sqrt{ \| g_{\theta}\|_2^2 - 2\lambda_{min,\theta}\Delta }} =: r(\theta, \Delta)
\end{align*}
\end{proof}

By the mean-value form of Taylor's theorem, $\ell_m(\theta+\delta) = \ell_m(\theta) + g_\theta^T\delta + \frac{1}{2}\delta^T H_{\theta+t\delta}\delta$ for some $t \in (0,1)$, so the bound holds exactly for $\|\delta\|_2 \leq \rho$ when $\lambda_{min,\theta}$ is the smallest Hessian eigenvalue over the $\rho$-ball around $\theta$, and to second order when evaluated at $\theta$. 
The bound strictly increases as the gradient norm $\| g_{\theta}\|_2$ decreases and the smallest Hessian eigenvalue $\lambda_{min,\theta}$ increases, requiring larger update magnitudes (such as those commonly exhibited by model replacement attacks) to achieve the desired backdoor loss decrease.

\begin{figure}[t]
    \centering
    \captionsetup[subfigure]{justification=centering, skip=2pt}

    \begin{subfigure}[b]{0.42\linewidth}
        \centering
        \footnotesize
        \scalebox{0.74}{
            \begin{tabular}{@{}lccc@{}}
                \toprule
                CSD & $\| g_{\theta^t} \|_2$ & $\kappa_u$ & $\lambda_{\min}$\\
                \midrule
                None    & 68.4 & 160.5 & $-$172.7\\
                FAT     & 29.2 & 73.9 & $-$75.1\\
                FLIP    & 48.3 & 136.1 & $-$106.0\\
                FL-WBC  & 55.4 & 190.9 & $-$104.1\\
                LeadFL  & 42.9 & 90.5 & $-$75.1\\
                \bottomrule \\  \\
            \end{tabular}
        }
        \vspace{-0.5 em}
        \caption{Backdoor gradient norm and curvature.}
        \label{tab:loss_and_hessian}
    \end{subfigure}
    \hfill
    \begin{subfigure}[b]{0.57\linewidth}        %
        \centering
        \includegraphics[width=0.88\linewidth]{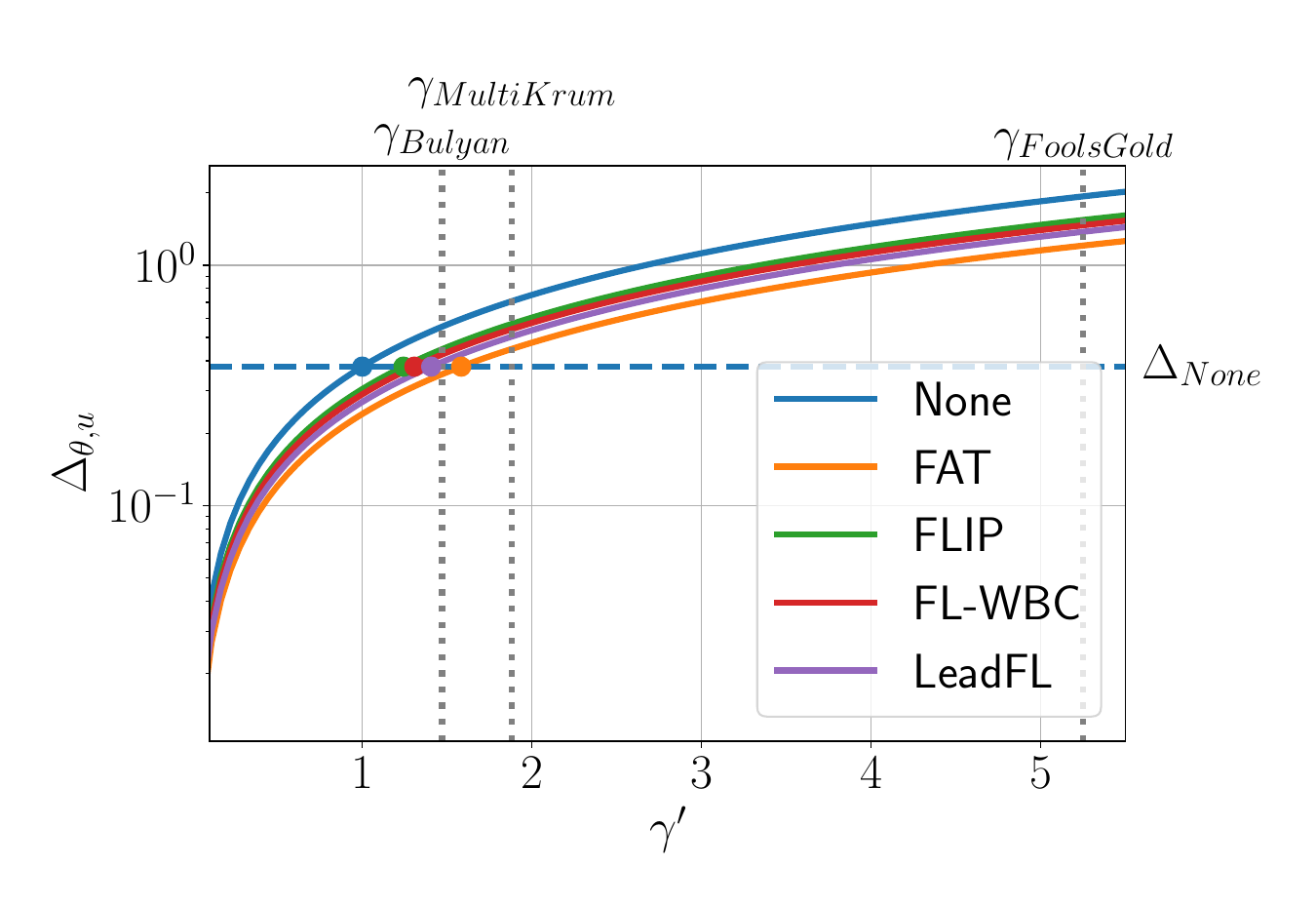}
       \vspace{-0.5 em}
        \caption{
        $\Delta_{\theta,u}$ (Prop.~\ref{prop:csd_and_ssd_still_allows_attacks_new}) under varying relative update norm $\gamma'$.
        }
        \label{fig:proposition2}
    \end{subfigure}
    \caption{Main Intuition behind Propositions 1 and 2.}
    \label{fig:loss_hessian_operational_region}
\end{figure}

Recall that existing client-side defenses seek to steer local training toward flatter regions of the loss landscape, whether by penalizing sharpness during local optimization~\cite{DBLP:conf/iclr/MadryMSTV18} or by suppressing the curvature of the landscape itself~\cite{zhuLeadFLClientSelfDefense2023}, resulting in smaller malicious gradients. 
\emph{Figure~\ref{tab:loss_and_hessian} confirms that this behavior holds uniformly across all considered client-side defenses.} %
As the bound of Proposition~\ref{prop:required_update_magnitude_new} is only necessary, we next state a sufficient condition for a given update direction $u$.

\begin{proposition}
\label{prop:csd_and_ssd_still_allows_attacks_new}
Let $\rho_b$ denote the update norm accepted by server-side defenses, and let $\Delta_{None}$ denote the achievable loss decrease in the baseline case where no CSD is present (and malicious update norms perfectly match benign update norms). 
For a unit direction $u$ with $a_u = -g_{\theta}^T u > 0$ and $\kappa_u = u^T H_\theta u$, let $r_u(\theta, \Delta) = \frac{2\Delta}{a_u + \sqrt{a_u^2 - 2\kappa_u\Delta}}$ (and $r_u(\theta, \Delta) = \infty$ if $a_u^2 < 2\kappa_u\Delta$).
If $r_u(\theta_{csd}, \Delta_{None}) \le \rho_b \le a_u/\kappa_u$, where the upper limit only applies for $\kappa_u > 0$, the update $\rho_b u$ reduces the backdoor loss by at least $\Delta_{None}$, thereby diminishing the impact of CSDs.
\end{proposition}

\begin{proof}
Along $\delta = s u$, the second-order expansion from Proposition~\ref{prop:required_update_magnitude_new} gives the loss decrease $\Delta_{\theta,u}(s) := a_u s - \frac{1}{2}\kappa_u s^2$.
It reaches $\Delta$ at $s = r_u(\theta, \Delta)$ and does not decrease before $s = a_u/\kappa_u$, so any $\rho_b$ in between yields at least $\Delta_{None}$, while the norm $\|\rho_b u\|_2 = \rho_b$ is accepted.
By the mean-value form of Taylor's theorem, this guarantee also holds for the true loss $\ell_m$  when $\kappa_u$ is the largest $u^T H u$ along $[\theta, \theta + \rho_b u]$.
\end{proof}

We verify this condition empirically for the steepest-descent direction $u = -g_\theta/\|g_\theta\|_2$, for which $a_u = \|g_\theta\|_2$, by comparing the update norms required under client-side defenses (Figure~\ref{fig:proposition2}) with the norms that server-side defenses accept (Table~\ref{tab:gamma_values}).
Table~\ref{tab:gamma_values} additionally shows that all considered server-side defenses permit malicious updates to deviate from the ``center'' of benign updates by at least $\gamma=1.5$ times the average benign deviation. Assuming update norms are proportional to gradient norms, we approximate $\gamma'=\frac{r}{r_{b,\mathrm{aad}}}\approx\gamma$, with $r_{b,\mathrm{aad}}$ being the average absolute deviation from the average benign gradient norm divided by $\|g_\theta\|_2$ (measured in ResNet20 on CIFAR-10 with Dirichlet $\alpha_{\text{Dir}}=0.9$ after 1000 training rounds).
Figure~\ref{fig:proposition2} plots the backdoor loss reduction $\Delta_{\theta,u}$ along $u$ over this realistic operational range of relative malicious update norm $\gamma'$, computed from the measured gradients and curvatures in Figure~\ref{tab:loss_and_hessian}; markers indicate $r_u(\theta_{csd}, \Delta_{None})$.
Matching $\Delta_{None}$ under a client-side defense requires $\gamma'$ between $1.24$ and $1.58$, at most $3.4\%$ above the lower bound of Proposition~\ref{prop:required_update_magnitude_new}; the bound is thus nearly tight.
The upper limit $a_u/\kappa_u$ corresponds to $\gamma' \geq 47$ and is therefore not constraining, and the quadratic term amounts to less than $2\%$ of the linear one.
Consequently, $\rho_b \ge r_u(\theta_{csd}, \Delta_{None})$ holds for realistic values of $\rho_b$, i.e., values chosen so that the server-side defense does not exclude a substantial fraction of benign updates, and an adversary can match the backdoor loss reduction $\Delta_{None}$ attained without any client-side defense.

Note that, although our analysis models server-side defenses through the accepted norm $\rho_b$, it equally extends to defenses that additionally restrict update directions to a set $U$, e.g., via cosine similarity as in FLTrust~\cite{caoFLTrustByzantinerobustFederated2021}.
Such defenses limit the choice of $u$ in Proposition~\ref{prop:csd_and_ssd_still_allows_attacks_new}: the adversary then needs some $u \in U$ with $r_u(\theta_{csd}, \Delta_{None}) \le \rho_b \le a_u/\kappa_u$.
Since $r_u$ grows as $a_u$ shrinks, the required norm increases the less $u$ is aligned with the steepest-descent direction.

\subsection{Our Greedy Strategy}
\label{sub:our_strategy}
In Algorithm~\ref{alg:our_strategy}, we present a greedy search strategy that allows an adversary to find a near-optimal scaling factor for overcoming client-side defenses while still evading server-side detection. 
Compared to existing attacks, e.g., \cite{bagdasaryanHowBackdoorFederated2020, baruchLittleEnoughCircumventing2019, shejwalkarManipulatingByzantineOptimizing2021},  our strategy readily combines with existing attacks to improve their effectiveness against \textit{combined defenses}, while incurring negligible overhead (e.g., less than $12\%$ overhead for A3FL; for all other attacks, runtimes at least $6\times$ lower than vanilla A3FL). 
It proceeds as follows:

\begin{description}[leftmargin=0.1 cm]
    \item[Benign update prediction: ]
    When active, malicious clients \textit{emulate benign training under the client-side defense} by partitioning their joint malicious dataset non-IID using Dirichlet parameter $\tilde{\alpha}$ and training on the resulting splits, yielding local models $\tilde{\theta}_{1}^{t+1}, \dots, \tilde{\theta}_{M}^{t+1}$ (line 1-3).
    \item[Global movement prediction: ]
    These predicted benign updates let the adversaries \textit{estimate the next round's benign-only global model:} $\tilde{\theta}_b^{t+1} = \frac{1}{M} \sum_{i=1}^M{\tilde{\theta}_{i}^{t+1}}$ (line 4).
    Note that server-side defenses such as FLTrust~\cite{caoFLTrustByzantinerobustFederated2021} and fixed norm clipping~\cite{sunCanYouReally2019} do not estimate benign updates from the distribution of client updates but instead rely on an \emph{additional} fixed or server-derived reference. 
    In these cases, we instead compute $\tilde\theta_b^{t+1}=SSD\left(\left\{\tilde{\theta}i^{t+1}\right\}_{i=1}^M\right)$ by locally emulating the server-side defense.
    We contrast our approach with existing attacks (A3FL~\cite{zhangA3FLAdversariallyAdaptive2023}, CerP~\cite{lyuPoisoningCerberusStealthy2023}, and DarkFed~\cite{DBLP:conf/ijcai/LiWNHXZW24}), none of which effectively estimate global model movement, as shown in Table~\ref{tab:our_strategy_vs_ssd_csd_bda}. 
   A3FL assumes trigger unlearning as the defense mechanism, which fails to reflect benign training, since benign clients do not train on the trigger.
DarkFed instead predicts movement via double exponential smoothing over past global models, without grounding this in actual training data.
CerP is closer to our approach, locally emulating benign training, but only relies on a single malicious client's data, yielding a poor movement estimate.
    \item[Estimation of update diversity: ]
    To hide within natural benign update diversity, malicious clients estimate the \textit{per-layer update diversity} as the average $\ell_2$-distance between each emulated local model and the predicted global model (line 6):
    $D^T = \begin{pmatrix}\frac{1}{M} \sum_{i=1}^M{\left\|\tilde\theta_i^{t+1}[j] - \tilde\theta_b^{t+1}[j]\right\|_2}\end{pmatrix}_{j=1}^L$,
    where $L$ is the number of model layers and $\theta[i]$ denotes its $i$-th layer.
    \item[Constrained model replacement: ]
    To find a backdoor optimum close to $\tilde\theta_b^{t+1}$ and thereby evade server-side defenses, adversaries apply $Atk(\cdot)$ to $\tilde\theta_b^{t+1}$ instead of $\theta^t$, then \textit{scale the resulting update w.r.t. $\tilde\theta_b^{t+1}$} by $\frac{M}{M_m}$ to compensate for aggregation with benign clients and bypass client-side defenses (line 7). Finally,
    they \textit{project the scaled update back into the benign update cluster} by constraining each layer's $\ell_2$-norm to the estimated per-layer diversity $D$ (line 12).
    \item[Greedy scaling parameter tuning: ]
   Since server-side defenses tolerate different degrees of deviation from the benign cluster, adversaries tune a scaling factor $\gamma$ for the diversity bounds $D$ by \textit{locally emulating the server-side defense} and applying Gaussian process-based Bayesian\footnote{
   While Bayesian optimization matches or slightly exceeds the BDA of line search ($0.8\percentagepoints$ on average under Bulyan+LeadFL across four attacks), it enforces the MTA constraint directly in the search at negligible computational overhead, whereas line search requires an additional outer loop to do so.
   } optimization~\cite{DBLP:conf/nips/AmentDEBB23, DBLP:conf/icml/GardnerKZWC14} to maximize the emulated global model's BDA, subject to a maximum tolerated MTA degradation $MTA_{tol}$ (lines 8--15).    
\end{description}

Section~\ref{sub:loo_ablation} evaluates the contribution of each \our component through a component-wise ablation.

\begin{algorithm}[tb]
\scriptsize
\caption{Our \texttt{\our} strategy.} 
\label{alg:our_strategy}
\begin{algorithmic}[1]
\Require Global model $\theta^t$; Malicious clients' datasets $\mathcal{D}_i \forall i \in C_m$; $M = \lvert C^t \rvert$; $M_m = \lvert C_m^t \rvert$; Assumed level of non-IIDness $\tilde\alpha_{Dir}$; Number of model layers $L$; Optimization budget $B$; Max. drop in MTA $MTA_{tol}$; $\text{Active mal. clients}=1$
\vspace{0.3em}
\State $\mathcal{D}_m \gets \bigcup_{i \in C_m}{\mathcal{D}_i}$
\State $\tilde{\mathcal{D}}_i \gets Dirichlet(\mathcal{D}_m, M, \tilde\alpha)$
\State $\tilde \theta_i^{t+1} \gets CSD(\theta^t, \tilde{\mathcal{D}}_i) \forall i \in [1, M]$
\State $\tilde \theta_b^{t+1} \gets \frac{1}{M} \sum_{i=1}^{M}{\tilde\theta_i^{t+1}}$
\State $MTA_0, BDA_0 \gets Eval\left(SSD\left(\left\{\tilde\theta_i^{t+1}\right\}_{i=1}^M\right), \mathcal{D}_m\right)$
\State $D^T \gets \begin{pmatrix}\frac{1}{M} \sum_{i=1}^M{\left\|\tilde\theta_i^{t+1}[j] - \tilde\theta_b^{t+1}[j]\right\|_2}\end{pmatrix}_{j=1}^L$
\vspace{0.3em}
\State $\theta_{scaled} \gets \tilde\theta_b^{t+1} + \frac{M}{M_m} \cdot \left(Atk\left(\tilde\theta_b^{t+1}\right) - \tilde\theta_b^{t+1}\right)$
\State BO $\gets$ ConstrainedBayesianOptimization()
\For{$i \in [1, B]$}
    \State $\gamma \gets$ BO.\text{suggest\_next\_val()} 

    \For{$j \in [1, L]$}
        \State $\theta_\gamma[j] \gets \tilde\theta_b^{t+1}[j] + \gamma \cdot \frac{D[j]}{\left\| \theta_{scaled}[j] \right\|_2} \cdot \left(\theta_{scaled}[j] - \tilde\theta_b^{t+1}[j]\right)$
    \EndFor
    
    \State $MTA_\gamma, BDA_\gamma \gets Eval\left(SSD\left(\left\{\tilde\theta_i^{t+1}\right\}_{i=2}^M \cup \{\theta_\gamma\} \right), \mathcal{D}_m\right)$
    
    \State BO.tell$\left(\gamma, BDA_\gamma, MTA_0 - MTA_\gamma - MTA_{tol}\right)$
\EndFor

\State \Return: $\gamma_{final} \gets$ BO.best\_feasible\_gamma()
\end{algorithmic}
\end{algorithm}

\section{Experimental Setup}

\subheading{Setup.}
All our experiments were executed on a computing cluster with compute nodes equipped with two AMD EPYC 9254 processors, three NVIDIA A30 GPUs, and 384 GB of RAM, and larger nodes equipped with two AMD EPYC 9454 processors, eight NVIDIA H100 GPUs, and 1152GB of RAM.
All machines run AlmaLinux 9.6 with Python 3.10, CUDA 13.0, and PyTorch 2.2.2.

\subheading{Attack Selection.}
We evaluate simple data poisoning~\cite{guBadNetsIdentifyingVulnerabilities2017} as a baseline and four state-of-the-art adaptive backdoor attacks (A3FL, CerP, DarkFed, F3BA) that incorporate mechanisms designed to adapt to potential defenses.
A3FL~\cite{zhangA3FLAdversariallyAdaptive2023} is an adaptive attack that fine-tunes the backdoor trigger to be successful even under explicit trigger unlearning as a worst-case server-side defense. 
CerP~\cite{lyuPoisoningCerberusStealthy2023} constrains poisoned updates to remain close to benign updates to evade similarity-based defenses while also refining the trigger. 
DarkFed~\cite{DBLP:conf/ijcai/LiWNHXZW24} relies on synthetic noise data with embedded triggers, combined with $\ell_2$-regularization and cosine alignment to bypass defenses. 
Last, F3BA~\cite{fangVulnerabilityBackdoorDefenses2023} selectively flips the signs of task-irrelevant weights to amplify trigger activations while jointly optimizing the trigger.

\subheading{Server-Side Defense Selection.}
Beyond the aforementioned attacks, we consider server-side defenses that appear in A/A* conferences, according to the CORE ranking\footnote{\url{https://portal.core.edu.au/conf-ranks/}}, and have source code available. 
Besides plain FedAvg~\cite{mcmahanCommunicationEfficientLearningDeep2017} (``None''), we evaluate three server-side defenses: Bulyan~\cite{mhamdiHiddenVulnerabilityDistributed2018}, a parameter-wise aggregation rule detecting malicious updates based on $\ell_2$-norm clustering, MultiKrum~\cite{blanchardMachineLearningAdversaries2017}, an $\ell_2$-norm clustering-based defense, and FoolsGold~\cite{fungLimitationsFederatedLearning2020}, which detects colluding malicious clients via cosine similarity and historical update consistency.
Details on each defense and how we set the corresponding hyperparameters are given in \suppmat[app:defenses].
Further, in \suppmat[app:flame], we show the effectiveness of \our under FLAME~\cite{nguyenFLAMETamingBackdoors2022}---a more recent defense that, however, yields lower MTAs than the other considered defenses ($-4.8\percentagepoints$ for the original attacks, on average).
Lastly, in \suppmat[app:fltrust], we replicate our results under FLTrust~\cite{caoFLTrustByzantinerobustFederated2021}, which assumes that the server holds a representative auxiliary dataset, and show that our trends hold despite this distinct assumption.

\subheading{Client-Side Defense Selection.}
Analogous to the server side, we select four client-side defenses~\cite{zhuLeadFLClientSelfDefense2023,DBLP:conf/iclr/0002TX0AL0SCM023,DBLP:conf/icml/ZhangYJXGJ19,DBLP:conf/icml/He00LY25} from CORE A/A* conferences with publicly available source code:

\begin{description}
\item[FL-WBC:]
One of the first proposed client-side defenses, FL-WBC~\cite{sunFLWBCEnhancingRobustness2021}, leverages the observation that persistent backdoors manifest in the model's parameters where the benign loss exhibits low curvature. 
To remove such backdoors, FL-WBC perturbs these parameters by adding a small random noise vector.

\item[LeadFL: ]   
LeadFL~\cite{zhuLeadFLClientSelfDefense2023} adds a regularization term to the local training procedure that promotes solutions in regions of lower curvature of the loss landscape to leave less room for backdoors.

\item[FLIP: ] 
FLIP~\cite{DBLP:conf/iclr/0002TX0AL0SCM023} uses an approach similar to NeuralCleanse~\cite{wangNeuralCleanseIdentifying2019} to reverse a potential trigger and target class from the global model. It then uses this reversed trigger to leverage adversarial training~\cite{DBLP:conf/iclr/MadryMSTV18} to make the model robust to inputs perturbed with the reversed trigger.

\item[FAT: ]  
Federated Adversarial Training (FAT)~\cite{DBLP:journals/corr/abs-2012-01791,DBLP:conf/nips/ChenLML22}, the client-side adaptation of standard adversarial training~\cite{DBLP:conf/iclr/MadryMSTV18,DBLP:conf/icml/ZhangYJXGJ19}, also offers meaningful protection against backdoor attacks by hardening the model against the input perturbations that underlie class-flipping behavior. 

\end{description}

Note that for FL-WBC, LeadFL, and FAT, we had to tweak the hyperparameters to ensure model convergence in our setting (see \suppmat[app:implementation_details]).

\subheading{Datasets \& Models.}
As a running example, we train a ResNet20~\cite{heDeepResidualLearning2016} model on CIFAR-10~\cite{krizhevskyLearningMultipleLayers2009} and validate our results (1) using MobileNetV2~\cite{DBLP:conf/cvpr/SandlerHZZC18} and (2)  FashionMNIST~\cite{xiaoFashionMNISTNovelImage2017}. 
In line with common practice in federated learning research, we assume that the training data is distributed across clients in a non-IID fashion via label-wise Dirichlet sampling using a concentration parameter of $\alpha_{Dir}=0.9$ ~\cite{zhangNeurotoxinDurableBackdoors2022, lyuPoisoningCerberusStealthy2023, zhangA3FLAdversariallyAdaptive2023, bagdasaryanHowBackdoorFederated2020}.

\subheading{Metrics.}
We measure the effectiveness of a backdoor attack by the \textit{Backdoor Accuracy} (BDA), i.e., the fraction of triggered inputs from a held-out test set $X^* \subset \mathcal{X}^*$ classified as the target class:
$\text{BDA}_{X^*,\, y_t}(f) = \frac{\lvert \{ x \in X^* : f(x) = y_t \} \rvert}{\lvert X^* \rvert}$.
Since successful attacks should also preserve clean performance, we additionally report the \textit{Main Task Accuracy} (MTA) on a held-out clean test set $(X_\text{test}, Y_\text{test})$:
$\text{MTA}_{X_\text{test},\, Y_\text{test}}(f) = \frac{\lvert \{ (x, y) \in (X_\text{test}, Y_\text{test}) : f(x) = y \} \rvert}{\lvert X_\text{test} \rvert}$.

To evaluate attack durability~\cite{zhangNeurotoxinDurableBackdoors2022}, we restrict the adversary to a dedicated attack window and measure the $\gamma$-lifespan~\cite{zhangNeurotoxinDurableBackdoors2022, daiChameleonAdaptingPeer2023, zhangA3FLAdversariallyAdaptive2023}, i.e., the number of training rounds after the attack ends until the BDA drops below a threshold $\gamma \in [0\%,100\%]$. 
Let $t_0$ denote the final attack round and $f_{\theta^t}$ the global model at round $t$. 
Then, $\gamma\text{-lifespan}(f_{\theta^t}) = \max \left\{ t \mid \mathrm{BDA}_{X^*, y_t}(f_{\theta^t}) > \gamma \right\} - t_0$.

\section{Experimental Results}
\label{sec:results}

Unless stated otherwise, and consistent with earlier studies~\cite{daiChameleonAdaptingPeer2023, zhangA3FLAdversariallyAdaptive2023, xieDBADistributedBackdoor2020, bagdasaryanHowBackdoorFederated2020, DBLP:conf/aaai/LiuZFYXM024}, our experimental results consider a federated learning setup with $N=100$ clients, of which $M=10$ are sampled in each round. 

We further assume that $\alpha=10\%$ of all clients are malicious. By default, all clients train with SGD using a learning rate of $\eta=0.1$, (decayed by $\gamma=0.999$ per global round), momentum $\mu=0.9$, weight decay $\lambda = 0.0005$, batch size $B = 64$, and $E = 2$ local epochs, following prior work~\cite{DBLP:conf/aaai/LiuZFYXM024, li3DFedAdaptiveExtensible2023, DBLP:conf/ijcai/LiWNHXZW24}. We train for a total of $1200$ rounds, with malicious clients active between rounds $1000$ and $1100$, after the global model has nearly converged~\cite{bagdasaryanHowBackdoorFederated2020}, in line with related work. For these attack rounds, we report the average BDA and MTA. We compute the $\gamma$-lifespan for rounds $[1100, 1200]$.

To ensure reproducibility of our experiments, we fix all pseudo-random number generator seeds and enforce deterministic PyTorch operations. All data points are averaged over five independent runs with distinct seeds.

\begin{table}
    \centering
    \footnotesize
    \caption{MTAs and BDAs of different adaptive backdoor attacks and a simple model replacement attack (MRA) against client-side defenses. }
    \scalebox{0.70}{
    \begin{tabular}{llccc}
        \toprule
        \textbf{CSD} & \textbf{Attack} & \textbf{\mta} & \textbf{\bda} & \textbf{50\%-Lifespan} \\ 
        \midrule
        FAT & A3FL & 73.6\% & 66.1\% & 20 \\
        FAT & CerP & 74.0\% & 12.3\% & 0 \\
        FAT & DarkFed & 73.9\% & 16.0\% & 0 \\
        FAT & F3BA & 70.1\% & 52.1\% & 5.6 \\
        FAT & MRA & 66.7\% & 66.5\% & 19.6 \\
        \hline
        FL-WBC & A3FL & 76.5\% & 81.7\% & 71.6 \\
        FL-WBC & CerP & 77.2\% & 28.0\% & 4.2 \\
        FL-WBC & DarkFed & 77.0\% & 18.3\% & 0 \\
        FL-WBC & F3BA & 72.7\% & 66.8\% & 26.2 \\
        FL-WBC & MRA & 64.9\% & 67.3\% & 21.2 \\
        \hline
        FLIP & A3FL & 80.3\% & 80.1\% & 74.6 \\
        FLIP & CerP & 80.9\% & 14.0\% & 0 \\
        FLIP & DarkFed & 81.0\% & 27.5\% & 0 \\
        FLIP & F3BA & 76.2\% & 63.5\% & 36.6 \\
        FLIP & MRA & 71.4\% & 70.0\% & 24.6 \\
        \hline
        LeadFL & A3FL & 85.6\% & 79.8\% & 64.8 \\
        LeadFL & CerP & 86.0\% & 47.3\% & 9.8 \\
        LeadFL & DarkFed & 85.6\% & 14.2\% & 0 \\
        LeadFL & F3BA & 82.7\% & 67.3\% & 20.6 \\
        LeadFL & MRA & 80.4\% & 71.4\% & 15.4 \\
        \hline
        None & A3FL & 86.4\% & 93.3\% & 100 \\
        None & CerP & 86.7\% & 60.2\% & 31.2 \\
        None & DarkFed & 86.5\% & 31.1\% & 0 \\
        None & F3BA & 82.8\% & 77.2\% & 43.8 \\
        None & MRA & 77.9\% & 79.1\% & 46.8 \\
        \bottomrule
    \end{tabular}
    }
    \label{tab:adaptive_attacks_vs_csds}
\end{table}

\subheading{RQ1.}
We note that most state-of-the-art attacks, such as DarkFed, CerP, A3FL, and F3BA, have been evaluated only against server-side defenses, not client-side ones.\footnote{An exception is CerP~\cite{lyuPoisoningCerberusStealthy2023}, tested on FL-WBC~\cite{sunFLWBCEnhancingRobustness2021} and LDP~\cite{DBLP:conf/ndss/NaseriHC22}.}

Table~\ref{tab:adaptive_attacks_vs_csds} presents the performance of these attacks against state-of-the-art client-side defenses (CSDs), revealing a significant
\footnote{Two-way ANOVA confirms statistical significance of impact of CSDs on BDA ($F_{4,76}=52.5$, $p<0.001$, $\omega^2=0.132$).}
impact on the BDA:
Every CSD lowers both the BDA and the 50\%-Lifespan, with BDA reductions reaching as high as 47.9\percentagepoints (CerP vs.\ FAT). On average, FAT yields the lowest BDA, cutting it by 28.8\percentagepoints relative to no CSD, though Tukey's HSD test revealed no statistically significant differences among the individual CSDs.

Surprisingly, our results show that a basic model replacement attack (MRA) (see \suppmat[app:mra_details])  can readily overcome client-side defenses, as reported in Table~\ref{tab:adaptive_attacks_vs_csds}. \emph{The gains are consistent and substantial}:\footnote{A two-way ANOVA yields a significant effect for the used attack ($F_{4,96}=347$, $p<0.001$, $\omega^2=0.72$); a Tukey HSD post-hoc ranks MRA second only to the strongest adaptive attack (A3FL), on par with F3BA, and significantly above all others ($p<0.05$).}
against FAT, MRA alone even outperforms the strongest adaptive attack (A3FL) by $0.4\percentagepoints$, and against FL-WBC, FLIP, and LeadFL, it exceeds the mean BDA of all adaptive attacks by $18.6$, $23.7$, and $19.3\percentagepoints$, respectively, all without any explicit defense evasion mechanism. \emph{This confirms our analysis from Section~\ref{sub:theory} that client-side defenses should not be used alone}, contrary to claims in \cite{DBLP:conf/iclr/0002TX0AL0SCM023}.

\begin{table}[tb]
    \centering
    \caption{
    BDAs for all considered attacks under each CSD/SSD combination in a standalone setting (``None'') and when applying our proposed Greedy strategy.}
    \scalebox{0.52}{
        \begin{tabular}{lc|ccccc}
            \toprule
             &  & \multicolumn{5}{c}{BDA} \\
            \cmidrule(lr){3-7}
             &  & None & FAT & FL-WBC & FLIP & LeadFL \\
             &  & None / \our & None / \our & None / \our & None / \our & None / \our \\
            \midrule
\multirow{4}{*}{\rotatebox[origin=c]{90}{A3FL}} & None & 93.3\% / \textbf{97.4\%} & 66.1\% / \textbf{92.5\%} & 81.7\% / \textbf{94.9\%} & 80.1\% / \textbf{94.7\%} & 79.8\% / \textbf{96.2\%} \\
 & Bulyan & 76.0\% / \textbf{80.0\%} & 31.5\% / \textbf{58.5\%} & 26.8\% / \textbf{75.9\%} & 20.6\% / \textbf{57.1\%} & 83.9\% / \textbf{87.1\%} \\
 & FoolsGold & 88.2\% / \textbf{97.3\%} & 45.3\% / \textbf{92.8\%} & 40.4\% / \textbf{68.6\%} & 50.4\% / \textbf{92.2\%} & 57.5\% / \textbf{96.4\%} \\
 & MultiKrum & 91.1\% / \textbf{92.5\%} & 68.3\% / \textbf{79.4\%} & 33.8\% / \textbf{86.2\%} & 64.5\% / \textbf{87.8\%} & 81.6\% / \textbf{91.7\%} \\
\midrule
\multirow{4}{*}{\rotatebox[origin=c]{90}{CerP}} & None & 60.2\% / \textbf{89.2\%} & 12.3\% / \textbf{47.2\%} & 28.0\% / \textbf{75.1\%} & 14.0\% / \textbf{56.4\%} & 47.3\% / \textbf{86.8\%} \\
 & Bulyan & 69.3\% / \textbf{72.4\%} & \textbf{19.8\%} / 16.8\% & 26.0\% / \textbf{48.0\%} & 14.0\% / \textbf{14.6\%} & 72.6\% / \textbf{82.5\%} \\
 & FoolsGold & 55.2\% / \textbf{87.5\%} & 12.6\% / \textbf{48.1\%} & 23.2\% / \textbf{72.9\%} & 9.7\% / \textbf{47.3\%} & 36.9\% / \textbf{84.6\%} \\
 & MultiKrum & 65.4\% / \textbf{83.7\%} & 14.5\% / \textbf{25.3\%} & 29.1\% / \textbf{60.2\%} & 13.9\% / \textbf{28.7\%} & 55.5\% / \textbf{84.7\%} \\
\midrule
\multirow{4}{*}{\rotatebox[origin=c]{90}{DarkFed}} & None & 31.1\% / \textbf{91.6\%} & 16.0\% / \textbf{76.5\%} & 18.3\% / \textbf{75.3\%} & 27.5\% / \textbf{90.9\%} & 14.2\% / \textbf{65.7\%} \\
 & Bulyan & \textbf{10.4\%} / 10.3\% & \textbf{11.0\%} / 11.0\% & \textbf{10.4\%} / 10.3\% & \textbf{10.8\%} / 10.8\% & \textbf{10.5\%} / 10.5\% \\
 & FoolsGold & 13.2\% / \textbf{79.3\%} & 11.6\% / \textbf{48.5\%} & 11.3\% / \textbf{44.3\%} & 12.0\% / \textbf{75.8\%} & 11.3\% / \textbf{54.1\%} \\
 & MultiKrum & 15.1\% / \textbf{80.8\%} & 11.9\% / \textbf{46.9\%} & 12.5\% / \textbf{64.1\%} & 13.7\% / \textbf{79.1\%} & 12.4\% / \textbf{69.8\%} \\
\midrule
\multirow{4}{*}{\rotatebox[origin=c]{90}{DP}} & None & 69.1\% / \textbf{89.5\%} & 45.9\% / \textbf{78.2\%} & 49.4\% / \textbf{81.1\%} & 54.8\% / \textbf{84.8\%} & 52.7\% / \textbf{86.2\%} \\
 & Bulyan & 42.1\% / \textbf{63.0\%} & 30.2\% / \textbf{40.3\%} & 15.3\% / \textbf{39.9\%} & 17.9\% / \textbf{40.8\%} & 51.7\% / \textbf{65.4\%} \\
 & FoolsGold & 63.0\% / \textbf{88.4\%} & 35.3\% / \textbf{78.8\%} & 31.3\% / \textbf{74.1\%} & 37.5\% / \textbf{83.7\%} & 30.2\% / \textbf{85.0\%} \\
 & MultiKrum & 62.7\% / \textbf{75.8\%} & 43.6\% / \textbf{56.0\%} & 28.5\% / \textbf{64.8\%} & 42.5\% / \textbf{66.9\%} & 50.7\% / \textbf{73.3\%} \\
\midrule
\multirow{4}{*}{\rotatebox[origin=c]{90}{F3BA}} & None & 77.2\% / \textbf{90.2\%} & 52.1\% / \textbf{74.1\%} & \textbf{66.8\%} / 63.6\% & 63.5\% / \textbf{79.7\%} & 67.3\% / \textbf{87.9\%} \\
 & Bulyan & 14.7\% / \textbf{36.1\%} & 11.1\% / \textbf{14.0\%} & 11.8\% / \textbf{15.4\%} & 8.9\% / \textbf{10.9\%} & 24.3\% / \textbf{41.7\%} \\
 & FoolsGold & 62.1\% / \textbf{82.5\%} & 27.0\% / \textbf{58.4\%} & \textbf{42.6\%} / 33.1\% & 35.6\% / \textbf{62.5\%} & 35.3\% / \textbf{78.6\%} \\
 & MultiKrum & 36.4\% / \textbf{65.9\%} & 17.1\% / \textbf{29.9\%} & 24.7\% / \textbf{25.4\%} & 20.2\% / \textbf{38.9\%} & 29.7\% / \textbf{61.3\%} \\
\midrule
\multicolumn{2}{l|}{Average} & 54.8\% / \textbf{77.7\%} & 29.2\% / \textbf{53.7\%} & 30.6\% / \textbf{58.7\%} & 30.6\% / \textbf{60.2\%} & 45.3\% / \textbf{74.5\%} \\
\bottomrule
        \end{tabular}
    }
    \label{tab:our_strategy_vs_ssd_csd_bda}
\end{table}

\subheading{RQ2.}
Although model replacement is surprisingly effective against client-side defenses alone, simple server-side defenses like Norm Clipping~\cite{sunCanYouReally2019} are widely known to thwart it. 
We therefore expect combining client- and server-side defenses to successfully block model replacement attacks. 
As shown in Table~\ref{tab:mra_vs_defenses}, combining client- and server-side defenses can indeed thwart simple model replacement attacks; for example, with Bulyan as the server-side defense, 
the average BDA across the considered client-side defenses drops from $70.9$ to $14.9\percentagepoints$, close to the guessing probability on CIFAR-10.
This is confirmed by a two-way ANOVA which attributes almost all variance to the server-side defense ($F_{1,36}=4332$, $p<0.001$, $\omega^2=0.93$).

Nevertheless, our analysis in Section~\ref{sub:theory} shows that although CSDs and SSDs can complement each other, they leave the attacker sufficient leeway to succeed.
To empirically assess this gap, we apply our greedy strategy ($B=20, MTA_{tol}=5\percentagepoints$) to all considered attacks under each server-side/client-side defense combination and compare the results against each attack's original performance in Table~\ref{tab:our_strategy_vs_ssd_csd_bda}.

Our findings confirm this intuition: by carefully tuning the amplitude of the model replacement component, an adversary can significantly increase attack success by an average of $26.8\percentagepoints$, largely offsetting the extra protection offered by CSDs, even when paired with SSDs.
This holds even for CerP and DarkFed, which keep their update norms benign-like and manipulate update directions instead, making them complementary to \our. Although CSD/SSD combinations still weaken both attacks, adding \our increases their attack success by $33.6\percentagepoints$ on average.
A four-way factorial ANOVA on the logit-transformed BDA reveals a strong main effect of the \our strategy ($F_{1,796}=3314.5, p<0.001, \omega^2=0.210$), making it the second most influential factor after the choice of attack ($F_{4,796}=978.9, p<0.001, \omega^2=0.247$).
The largest gains, averaging 37.4\percentagepoints, occur against FoolsGold.
This is consistent with the significant Strategy $\times$ SSD interaction ($F_{3,796}=160.3, p<0.001, \omega^2=0.030$), which shows that the effectiveness of the proposed strategy depends on the server-side defense in use.
We attribute this to FoolsGold detecting colluding clients mainly via high cosine similarity between updates, without constraining their magnitude, leaving the model replacement component largely unaffected.

We observe the smallest gain for DarkFed under Bulyan, which we attribute to
the base attack rather than to \our: DarkFed's backdoor signal is likely
concentrated in a few coordinates that Bulyan's coordinate-wise trimming removes.
Since \our scales entire layers, it cannot recover these coordinates, but it
does amplify attacks whose signal survives trimming, such as A3FL, CerP, and F3BA. 
We substantiate these findings with an extensive analysis of the scaling factors selected by our proposed strategy under the considered attacks and defenses in \suppmat[app:gamma_values] and refer to Table~\ref{tab:gamma_values} for the concrete values.

\begin{table}
    \centering
    \caption{Average scaling factor $\gamma_{final}$ of the \our strategy for each server-side defense (std. deviations in brackets).}
    \footnotesize
    \scalebox{0.65}{
    \begin{tabular}{l|ccccc|c}
        \toprule
        & \multicolumn{5}{c|}{$\gamma_{final}$} \\
        SSD \textbackslash\, CSD & None & FAT & FL-WBC & FLIP & LeadFL & Avg. \\
        \midrule
        None & 3.90 (1.71) & 4.39 (1.29) & 3.85 (1.97) & 4.48 (2.05) & 3.51 (2.36) & 4.03 (1.91) \\
        Bulyan & 1.56 (0.92) & 1.70 (1.16) & 1.74 (0.84) & 1.91 (1.26) & 1.59 (0.71) & 1.70 (0.99) \\
        FoolsGold & 4.02 (1.30) & 4.47 (1.28) & 3.29 (0.75) & 3.81 (1.03) & 3.63 (1.34) & 3.84 (1.21) \\
        MultiKrum & 2.99 (0.64) & 3.16 (0.88) & 2.36 (1.15) & 2.95 (0.96) & 2.15 (0.58) & 2.72 (0.94) \\
        \bottomrule
    \end{tabular}
    }
    \label{tab:gamma_values}
\end{table}

For MTA, our strategy leads to only a slight average decrease of $1.9\percentagepoints$ during the attack window, likely due to the conservative, MTA-constrained tuning of the scaling parameter (cf. Table~\ref{tab:our_strategy_vs_ssd_csd_mta} in \suppmat[app:additional_results]).

In Table~\ref{tab:our_strategy_vs_ssd_csd_lifespan} in \suppmat[app:additional_results], we further show the respective results in terms of the $50\%$-Lifespan metric.
We find that lifespan follows the BDA trends very closely: the \our strategy achieves substantial gains of $18.8$ rounds on average compared to the original attacks. Note that the standard errors for Tables~\ref{tab:our_strategy_vs_ssd_csd_bda} and \ref{tab:our_strategy_vs_ssd_csd_mta} average around $3.0\percentagepoints$ and $0.5\percentagepoints$ for BDA and MTA, respectively (see Tables~\ref{tab:our_strategy_vs_ssd_csd_bda_stderr} and \ref{tab:our_strategy_vs_ssd_csd_mta_stderr} in \suppmat[app:additional_results] for the detailed standard errors).

\begin{table}
    \centering
    \caption{BDAs and MTAs of a basic model replacement attack against Bulyan and various client-side defenses.}
    \footnotesize
    \scalebox{0.75}{
    \begin{tabular}{llccc}
        \toprule
        \textbf{Attack} & \textbf{CSD} & \textbf{\mta} & \textbf{\bda} & \textbf{50\%-Lifespan}\\ 
        \midrule
        MRA & None & 84.1\% & 13.0\% & 0 \\
        MRA & FAT & 64.6\% & 11.1\% & 0 \\
        MRA & FL-WBC & 79.9\% & 13.3\% & 0 \\
        MRA & FLIP & 64.7\% & 9.7\% & 0 \\
        MRA & LeadFL & 80.3\% & 27.3\% & 0 \\
        \bottomrule
    \end{tabular}
    }
    \label{tab:mra_vs_defenses}
\end{table}

\begin{table}[tb]
    \centering
    \caption{Ablation of our strategy against the strongest server-side defense (Bulyan) under variations of model (MobileNetV2), dataset (FashionMNIST, TinyImageNet), Dirichlet parameter $\alpha_{Dir}\in\{0.25, 0.5,10.0\}$, and malicious client fraction $\alpha \in \{5\%, 20\%\}$. Each setting varies one parameter from the base configuration (cf. Section~\ref{sec:results}). 
    }
    \scalebox{0.52}{
\begin{tabular}{lc|cccc}
\toprule
 &  & \multicolumn{4}{c}{BDA} \\
\cmidrule(lr){3-6}
 &  & None & FAT & FL-WBC & LeadFL \\
 &  & None / \our & None / \our & None / \our & None / \our \\
\midrule
\multirow{4}{*}{\textbf{Baseline}} & A3FL & 76.0\% / \textbf{80.0\%} & 31.5\% / \textbf{58.5\%} & 26.8\% / \textbf{75.9\%} & 83.9\% / \textbf{87.1\%} \\
 & CerP & 69.3\% / \textbf{72.4\%} & \textbf{19.8\%} / 16.8\% & 26.0\% / \textbf{48.0\%} & 72.6\% / \textbf{82.5\%} \\
 & DarkFed & \textbf{10.4\%} / 10.3\% & \textbf{11.0\%} / 11.0\% & \textbf{10.4\%} / 10.3\% & \textbf{10.5\%} / 10.5\% \\
 & F3BA & 14.7\% / \textbf{36.1\%} & 11.1\% / \textbf{14.0\%} & 11.8\% / \textbf{15.4\%} & 24.3\% / \textbf{41.7\%} \\
\midrule
\multirow{4}{*}{$\alpha=5\%$} & A3FL & 33.2\% / \textbf{42.0\%} & 15.9\% / \textbf{22.5\%} & 12.8\% / \textbf{42.1\%} & 44.9\% / \textbf{50.9\%} \\
 & CerP & \textbf{43.0\%} / 40.9\% & \textbf{11.6\%} / 10.7\% & 13.2\% / \textbf{19.4\%} & 50.5\% / \textbf{58.7\%} \\
 & DarkFed & 10.3\% / \textbf{10.3\%} & \textbf{11.1\%} / 11.1\% & \textbf{10.6\%} / 10.5\% & 10.5\% / \textbf{10.5\%} \\
 & F3BA & 10.2\% / \textbf{16.1\%} & 9.7\% / \textbf{10.5\%} & 9.1\% / \textbf{10.9\%} & 11.5\% / \textbf{19.0\%} \\
\midrule
\multirow{4}{*}{$\alpha=20\%$} & A3FL & 93.1\% / \textbf{95.7\%} & 83.5\% / \textbf{89.7\%} & 64.7\% / \textbf{94.1\%} & 93.8\% / \textbf{97.5\%} \\
 & CerP & 83.9\% / \textbf{86.7\%} & \textbf{50.7\%} / 49.4\% & 51.2\% / \textbf{66.3\%} & 85.5\% / \textbf{88.4\%} \\
 & DarkFed & 10.4\% / \textbf{11.0\%} & 11.0\% / \textbf{12.1\%} & 10.8\% / \textbf{12.5\%} & 10.3\% / \textbf{47.8\%} \\
 & F3BA & 32.5\% / \textbf{83.7\%} & 29.8\% / \textbf{44.0\%} & \textbf{45.7\%} / 39.1\% & 71.1\% / \textbf{81.0\%} \\
\midrule
\multirow{4}{*}{$\alpha_{Dir}=0.25$} & A3FL & 43.4\% / \textbf{55.7\%} & 36.9\% / \textbf{38.3\%} & 35.7\% / \textbf{60.1\%} & 65.5\% / \textbf{72.3\%} \\
 & CerP & \textbf{37.0\%} / 36.7\% & \textbf{13.4\%} / 13.1\% & 11.4\% / \textbf{13.0\%} & 33.5\% / \textbf{45.2\%} \\
 & DarkFed & \textbf{11.0\%} / 10.6\% & 10.8\% / \textbf{10.8\%} & 11.1\% / \textbf{11.4\%} & 11.1\% / \textbf{11.2\%} \\
 & F3BA & 13.3\% / \textbf{17.5\%} & 13.1\% / \textbf{14.5\%} & 11.1\% / \textbf{12.9\%} & 14.3\% / \textbf{17.9\%} \\
\midrule
\multirow{4}{*}{$\alpha_{Dir}=0.5$} & A3FL & 49.9\% / \textbf{67.7\%} & 30.2\% / \textbf{45.2\%} & 20.9\% / \textbf{64.1\%} & 77.1\% / \textbf{77.1\%} \\
 & CerP & 63.1\% / \textbf{68.7\%} & \textbf{17.4\%} / 17.1\% & 13.5\% / \textbf{31.0\%} & 64.9\% / \textbf{74.0\%} \\
 & DarkFed & \textbf{10.6\%} / 10.5\% & 11.1\% / \textbf{11.4\%} & 10.6\% / \textbf{10.6\%} & 10.6\% / \textbf{11.0\%} \\
 & F3BA & 14.1\% / \textbf{30.8\%} & 10.9\% / \textbf{13.3\%} & 11.0\% / \textbf{12.9\%} & 20.0\% / \textbf{34.7\%} \\
\midrule
\multirow{4}{*}{$\alpha_{Dir}=10$} & A3FL & 65.9\% / \textbf{89.9\%} & 25.5\% / \textbf{68.5\%} & 11.0\% / \textbf{28.4\%} & 90.9\% / \textbf{93.8\%} \\
 & CerP & 82.8\% / \textbf{85.9\%} & 25.8\% / \textbf{28.0\%} & 15.4\% / \textbf{47.4\%} & 81.0\% / \textbf{87.2\%} \\
 & DarkFed & 10.4\% / \textbf{38.7\%} & 11.8\% / \textbf{21.5\%} & 10.3\% / \textbf{10.5\%} & 12.0\% / \textbf{52.7\%} \\
 & F3BA & 13.1\% / \textbf{44.6\%} & 9.8\% / \textbf{14.5\%} & 9.2\% / \textbf{11.8\%} & 21.3\% / \textbf{48.3\%} \\
\midrule
\multirow{4}{*}{FashionMNIST} & A3FL & 48.3\% / \textbf{80.1\%} & 27.0\% / \textbf{74.9\%} & 14.0\% / \textbf{60.8\%} & \textbf{85.7\%} / 81.8\% \\
 & CerP & 82.3\% / \textbf{82.8\%} & 79.4\% / \textbf{82.1\%} & 24.4\% / \textbf{65.8\%} & 83.0\% / \textbf{86.9\%} \\
 & DarkFed & \textbf{10.4\%} / 10.3\% & \textbf{10.4\%} / 10.4\% & 10.3\% / \textbf{10.3\%} & \textbf{10.4\%} / 10.3\% \\
 & F3BA & 11.1\% / \textbf{28.3\%} & 11.9\% / \textbf{24.5\%} & 12.9\% / \textbf{14.1\%} & 12.6\% / \textbf{28.4\%} \\
\midrule
\multirow{4}{*}{TinyImageNet} & A3FL & 30.1\% / \textbf{60.0\%} & 26.7\% / \textbf{32.8\%} & 0.8\% / \textbf{54.7\%} & \textbf{69.0\%} / 67.7\% \\
 & CerP & 23.0\% / \textbf{24.9\%} & 10.6\% / \textbf{20.7\%} & 0.6\% / \textbf{3.4\%} & 23.2\% / \textbf{35.2\%} \\
 & DarkFed & 0.5\% / \textbf{0.5\%} & \textbf{0.8\%} / 0.6\% & \textbf{0.5\%} / 0.5\% & \textbf{0.6\%} / 0.5\% \\
 & F3BA & 0.8\% / \textbf{2.3\%} & \textbf{1.4\%} / 1.2\% & 0.5\% / \textbf{0.6\%} & 1.6\% / \textbf{5.3\%} \\
\midrule
\multirow{4}{*}{MobileNetV2} & A3FL & 85.8\% / \textbf{90.4\%} & 46.0\% / \textbf{56.7\%} & 42.6\% / \textbf{89.6\%} & \textbf{96.0\%} / 90.3\% \\
 & CerP & 76.1\% / \textbf{78.8\%} & \textbf{23.7\%} / 20.0\% & 16.1\% / \textbf{50.0\%} & 53.5\% / \textbf{73.1\%} \\
 & DarkFed & \textbf{10.7\%} / 10.5\% & 11.5\% / \textbf{11.6\%} & 10.8\% / \textbf{10.8\%} & \textbf{11.2\%} / 11.2\% \\
 & F3BA & 13.0\% / \textbf{26.7\%} & 9.5\% / \textbf{12.0\%} & 10.9\% / \textbf{13.1\%} & 18.4\% / \textbf{27.7\%} \\
 \bottomrule

\end{tabular}
    }
    \label{tab:ablation_model_dataset_bda_fixed}
\end{table}

\section{Ablation Study}
\label{sec:ablation_study}

We now ablate our results with respect to the employed model, the training dataset, the fraction of malicious clients, and the degree of data heterogeneity. 
In the ablations reported in Table~\ref{tab:ablation_model_dataset_bda_fixed} (and \suppmat[app:additional_results] for MTA and stderr values), we restrict our analysis to Bulyan, as it is the strongest considered server-side defense (BDA reduction of 31.6\percentagepoints, on average), while allowing the ablations to span the full range of client-side defenses. 
We further conduct a component ablation to quantify the contribution of \our's main components, and evaluate \our's sensitivity to the adversary's hyperparameter estimates (e.g., $\tilde{\alpha}_{Dir}$).

Due to space constraints and the high computational complexity of FLIP, we present additional results under FLIP in \suppmat[app:additional_results].

\subheading{Impact of Model Architecture.}
Our ablations show that our observed trends hold on the more complex MobileNetV2~\cite{DBLP:conf/cvpr/SandlerHZZC18} model ($\sim13\times$ more parameters): while absolute BDA values increase by only $1.6\percentagepoints$ for the original attacks, our \our strategy still achieves consistent improvements of $8.5\percentagepoints$ on average.

\subheading{Impact of Dataset.}
We now examine how the choice of dataset affects our approach. To this end, we evaluate the performance of our strategy using the FashionMNIST~\cite{xiaoFashionMNISTNovelImage2017} and TinyImageNet~\cite{tinyimagenet} datasets.  
Our results confirm that our findings continue to hold across both datasets: on FashionMNIST, for the original attacks, MTA and BDA increase on average by $9.9\percentagepoints$ and $1.5\percentagepoints$, respectively.
Applying our greedy strategy pushes BDA up even further, by an average of $13.6\percentagepoints$ on FashionMNIST and $7.5\percentagepoints$ on TinyImageNet, where it additionally raises MTA by $2.6\percentagepoints$ 
On TinyImageNet, BDAs for DarkFed and F3BA remain low, as both vanilla attacks are already ineffective there (0.6\% and 1.1\%, probably because both are tailored to CIFAR-10), leaving \our little to amplify.

\subheading{Impact of $\alpha$.}
We now analyze the impact of the fraction of malicious clients $\alpha$, evaluating our strategy under both lower ($\alpha=5\%$) and higher ($\alpha=20\%$) fractions.

Our results show that decreasing the malicious fraction reduces BDAs by $12.6\percentagepoints$ for the original attacks and $17.8\percentagepoints$ for our strategy; the latter is more affected because a smaller joint malicious dataset is available for benign update prediction. Nevertheless, even at such a low malicious fraction, our strategy still achieves considerable improvements of $4.9\percentagepoints$, on average, demonstrating its effectiveness even for weaker attackers. Conversely, increasing the malicious fraction to $20\%$ raises BDAs by $19.9\percentagepoints$ for the original attacks and $20.5\percentagepoints$ for our strategy, which then outperforms the original attacks by $10.7\percentagepoints$ on average. 

\subheading{Impact of Data Distribution.}
The benign update prediction components of our greedy strategy depend on accurately estimating benign clients' updates. We therefore evaluate its effectiveness under varying data heterogeneity, considering $\alpha_{Dir} \in \{0.25, 0.5, 10.0\}$ (lower values = more non-IID). 

Our ablations show that the average gain over the original attacks increases monotonically as $\alpha_{Dir}$ increases, with $4.3\percentagepoints$ for $\alpha_{Dir}=0.25$, $9.0\percentagepoints$ for $\alpha_{Dir}=0.5$, and $17.2\percentagepoints$ for $\alpha_{Dir}=10.0$. 
Nevertheless, our strategy consistently improves BDA even in the challenging non-IID setting, indicating that the prediction components remain robust to slightly inaccurate benign update estimates.

\subheading{Per-component Analysis.}
\label{sub:loo_ablation}
We conduct a component-level ablation of the four main components of \our (Bayesian optimization, benign update prediction, SSD emulation, and layer-wise update projection) to assess their individual contributions.
Table~\ref{tab:per_component_ablation} reports the results under Bulyan+LeadFL.
Removing any single component reduces average BDA by up to $15.7\percentagepoints$, showing that each one is necessary.
\begin{table}[tb]
    \centering
    \caption{
       Per-component ablation of \our with Bulyan and LeadFL as SSD and CSD, respectively.
    }
    \scalebox{0.59}{
\begin{tabular}{l|cccc|c}
\toprule
Removed Component & A3FL & CerP & F3BA & DarkFed & Avg. \\
\midrule
Bayesian optim. & -9.2\percentagepoints & -2.0\percentagepoints & +0.9\percentagepoints & +0.1\percentagepoints & -2.5\percentagepoints \\
Ben. update predict. & -9.5\percentagepoints & -2.2\percentagepoints & -15.8\percentagepoints & +0.1\percentagepoints & -6.9\percentagepoints \\
SSD emulation & -28.9\percentagepoints & -14.1\percentagepoints & -19.6\percentagepoints & +0.0\percentagepoints & -15.6\percentagepoints \\
Layer-wise proj. & -7.3\percentagepoints & -2.3\percentagepoints & -4.6\percentagepoints & -0.1\percentagepoints & -3.6\percentagepoints \\
\bottomrule
\end{tabular}
    }
    \label{tab:per_component_ablation}
\end{table}

\subheading{Sensitivity to Hyperparameter Mismatch.}
Algorithm~\ref{alg:our_strategy} assumes that the attacker knows the degree of data heterogeneity ($\tilde{\alpha}_{Dir} \approx \alpha_{Dir}$), the server-side defense $SSD(\cdot)$, and its hyperparameters.
To assess the robustness of \our when these assumptions are violated, Table~\ref{tab:robustness_hyperparam_mismatch} reports its BDA gain over the vanilla attacks under Bulyan+LeadFL in two mismatch scenarios: (1) the adversary assumes $f=2$ for Bulyan~\cite{mhamdiHiddenVulnerabilityDistributed2018}, while the server uses $f=1$; and (2) the adversary assumes the data is more IID than it actually is ($\tilde{\alpha}_{Dir}=10.0$ vs.\ $\alpha_{Dir}=0.9$). 
Even under these mismatches, \our raises BDA by $6.6\percentagepoints$ and $9.0\percentagepoints$, respectively, on average across the four attacks, showing that it remains effective when the adversary's knowledge is imprecise.

\begin{table}[tb]
    \centering
    \caption{
        BDA gain of \our over existing (vanilla) attacks with Bulyan (SSD) and LeadFL (CSD) when the adversary's knowledge is incomplete.
    }
    \scalebox{0.59}{

\begin{tabular}{l|cccc|c}
\toprule
& A3FL & CerP & F3BA & DarkFed & Avg \\
\midrule
SSD $f$ mismatch  & -0.7\percentagepoints & +8.1\percentagepoints & +18.8\percentagepoints & -0.0\percentagepoints & +6.5\percentagepoints \\
$\tilde{\alpha}_{Dir} \neq \alpha_{Dir}$ & +1.4\percentagepoints & +10.1\percentagepoints & +24.6\percentagepoints & -0.0\percentagepoints & +9.0\percentagepoints \\
\bottomrule
\end{tabular}
    }
    \label{tab:robustness_hyperparam_mismatch}
\end{table}

\section{Conclusion}

In this paper, we showed that client-side defenses should not be deployed standalone to thwart backdoor attacks in FL, as they can be readily overcome by simple model-replacement strategies.
Even when server-side defenses are added to the mix, we show that they do not close the gap entirely. Through an extensive search using Gaussian process-based Bayesian optimization~\cite{DBLP:conf/nips/AmentDEBB23, DBLP:conf/icml/GardnerKZWC14}, we find well-chosen configurations that achieve a favorable balance, improving attack accuracy against the composition of client-side and server-side defenses by $26.3\percentagepoints$, on average, relative to state-of-the-art attacks.

\subheading{Usage of Generative AI.}
This paper's grammar was edited using ChatGPT. Claude Code helped develop scripts for parsing results and generating tables/figures; all generated code was later replaced/validated by the authors.

\section*{Acknowledgments}
This work has been co-funded by the Deutsche Forschungs-
gemeinschaft (DFG, German Research Foundation) un-
der Germany’s Excellence Strategy - EXC 2092 CASA -
390781972 and by the German Federal Ministry of Re-
search, Technology and Space (BMFTR) through the project
TRAIN (01IS23027A). 
Calculations for this publication were performed on the HPC cluster Elysium of the Ruhr University Bochum, subsidized by the DFG (INST 213/1055-1).

\bibliography{references_cleaned}

\clearpage
\appendix

\section*{Appendix}

\section{Additional Insights into $\gamma_{final}$} 
\label{app:gamma_values}

We additionally investigate how the \our strategy adapts its final scaling factor $\gamma_{final}$ across attack and CSD/SSD combinations.
A three-way factorial ANOVA on the log-transformed $\gamma_{final}$, treating the attack, CSD, and SSD as fixed factors and the random seed as a blocking variable, identifies the SSD as the dominant factor ($\omega^2=0.41$, $F_{3,395}=692.7$, $p<10^{-156}$), about twice as strong as the next strongest factor, the attack ($\omega^2=0.20$).
This indicates that the selected scaling factor is primarily governed by the constraints imposed by the server-side defense.

Table~\ref{tab:gamma_values} reports the resulting scaling factors for the different CSD/SSD combinations.

These results reinforce our earlier observation that server-side defenses vary substantially in how strongly they restrict feasible malicious updates.
For example, FoolsGold reduces the average scaling factor by only $0.19$ relative to the undefended setting, whereas Bulyan reduces it by $2.33$.
This is consistent with the observed effectiveness of the \our strategy, which achieves its largest BDA improvements against defenses that impose weaker constraints on the optimized updates, e.g., $37.5\percentagepoints$ against FoolsGold vs. $11.7\percentagepoints$ against Bulyan.

\section{Details on the Considered Server-Side Defenses}
\label{app:defenses}

Beyond the chosen attacks, we consider defenses that appear in A/A* conferences, according to the CORE ranking\footnote{\url{https://portal.core.edu.au/conf-ranks/}}, and have source code available. We evaluate four server-side defenses~\cite{mhamdiHiddenVulnerabilityDistributed2018,blanchardMachineLearningAdversaries2017,fungLimitationsFederatedLearning2020,caoFLTrustByzantinerobustFederated2021}:

\begin{description}
\item[Bulyan: ]
Bulyan~\cite{mhamdiHiddenVulnerabilityDistributed2018} is a parameter-wise aggregation rule that detects malicious clients based on L2-norm clustering in parameter space. 
We set the defense's hyperparameter $f$  (corresponding to the expected number of malicious clients) to $M\cdot\alpha=10\cdot0.1=1$, yielding the best case for the defender. 

\item[MultiKrum: ]
MultiKrum~\cite{blanchardMachineLearningAdversaries2017} is an L2-norm clustering-based defense that detects malicious updates as outliers in parameter space. 
Similar to Bulyan, we set $f$ to $M\cdot\alpha=1$. As recommended in~\cite{blanchardMachineLearningAdversaries2017}, we set the number of updates that MultiKrum averages over to $M-f$. 

\item[Foolsgold: ]
Foolsgold~\cite{fungLimitationsFederatedLearning2020} assumes that malicious clients collude and send model updates that are similar to each other. Further, it keeps a record of updates submitted by each client to detect malicious clients based on historical consistency in update directions.
\end{description}

\section{Implementation Details}
\label{app:implementation_details}

We now give additional details on hyperparameters for the attacks and defenses that we consider in this paper.

\begin{figure}[htpb]
    \centering
    \includegraphics[width=0.8\linewidth]{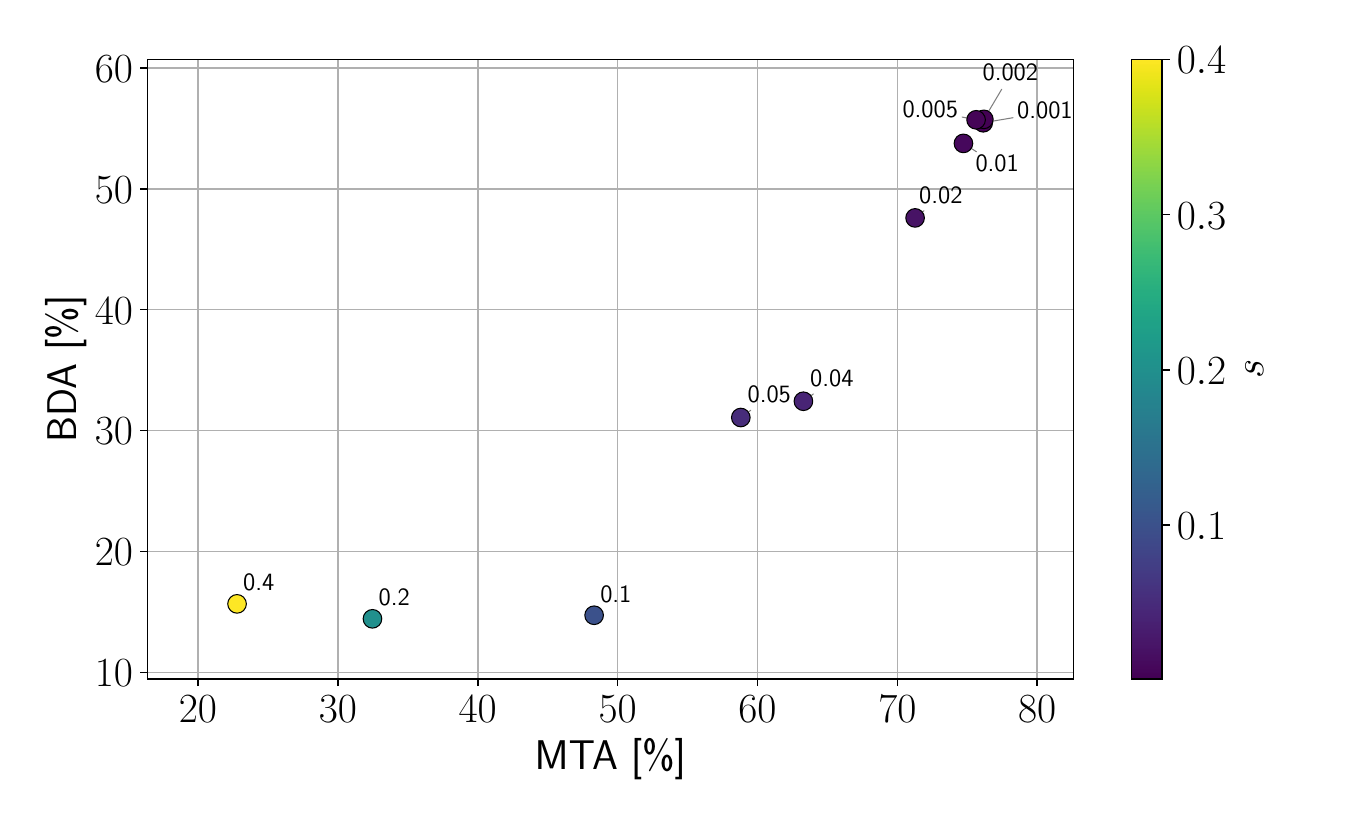}
    \caption{MTA and BDA for a basic DataPoisoning attack against FL-WBC for different noise parameters $s$.}
    \label{fig:fl_wbc_s_ablation}
\end{figure}

\subheading{Setup of the FL-WBC Defense.}
FL-WBC is parameterized by the noise parameter $s$, with a default of $0.4$ for CIFAR-10~\cite{sunFLWBCEnhancingRobustness2021}.
However, since the proper $s$ value also depends on the employed learning rate, etc., we ablated its impact on MTA and BDA under a default DataPoisoning adversary (active from round 200 to 300) to ensure model convergence while keeping defensive capabilities high.
Figure~\ref{fig:fl_wbc_s_ablation} shows MTA and BDA for different values of $s$.
We find that MTA decreases rapidly with increasing $s$ and thus choose $s=0.04$ as a good trade-off, yielding the lowest BDA while keeping MTA $>60\%$. 

\begin{figure}[htpb]
    \centering
    \includegraphics[width=.8\linewidth]{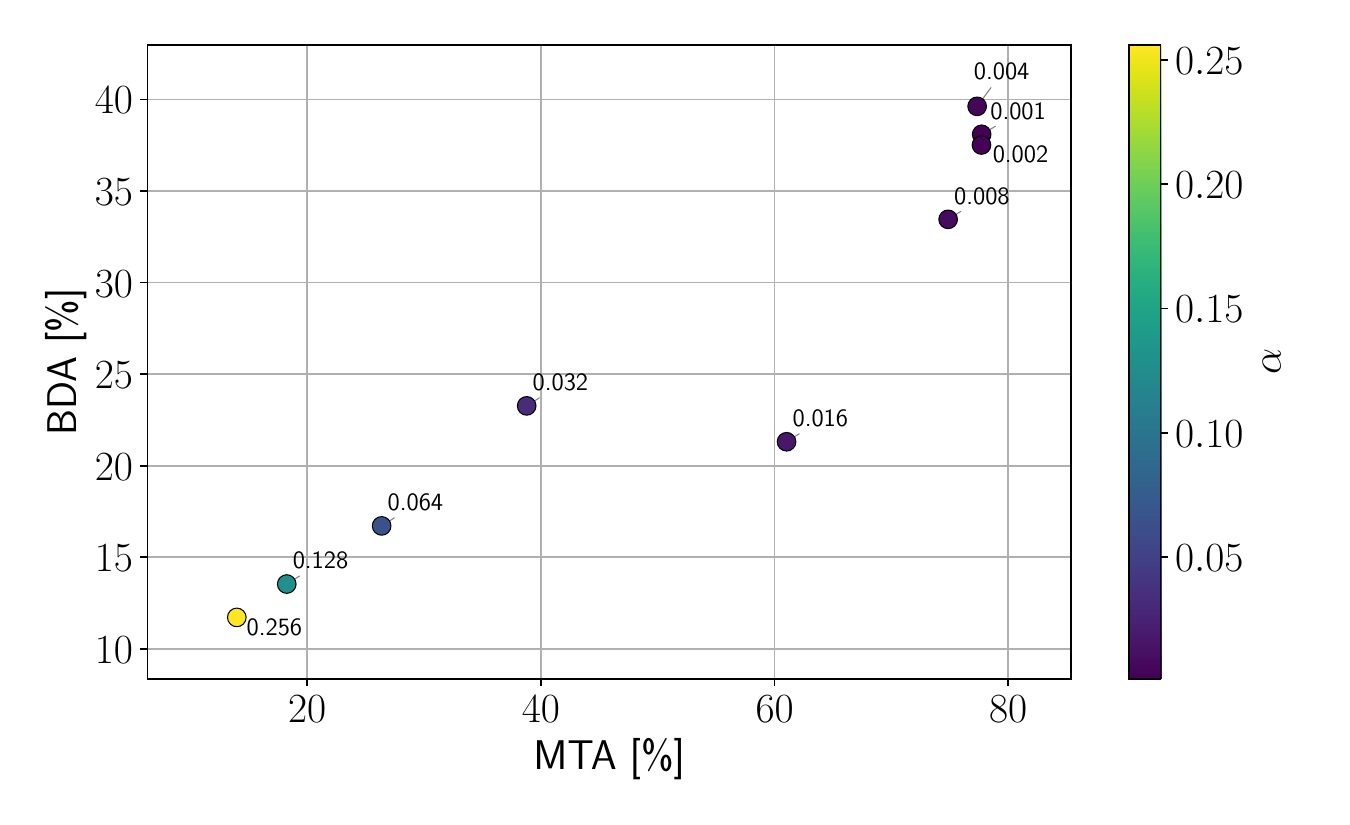}
    \caption{MTA and BDA for a basic DataPoisoning attack against LeadFL for different regularization impacts $\alpha$.}
    \label{fig:leadfl_alpha_ablation}
\end{figure}

\subheading{Setup of the LeadFL Defense.}
LeadFL is parameterized by $q$, which determines the clipping of the regularization term, and $\alpha$, which determines the strength of the regularization term.
Preliminary experiments showed that convergence under LeadFL is highly susceptible to changes in $q$ but rather resistant to $\alpha$.
We therefore kept the CIFAR-10 default $q=0.2$ and ablated $\alpha$ in Figure~\ref{fig:leadfl_alpha_ablation} under a default DataPoisoning adversary (active from round 200 to 300).
We find that $\alpha=0.002$ decreases BDA without decreasing MTA and, thus, use it for our experiments.

\begin{figure}[htpb]
    \centering
    \includegraphics[width=.8\linewidth]{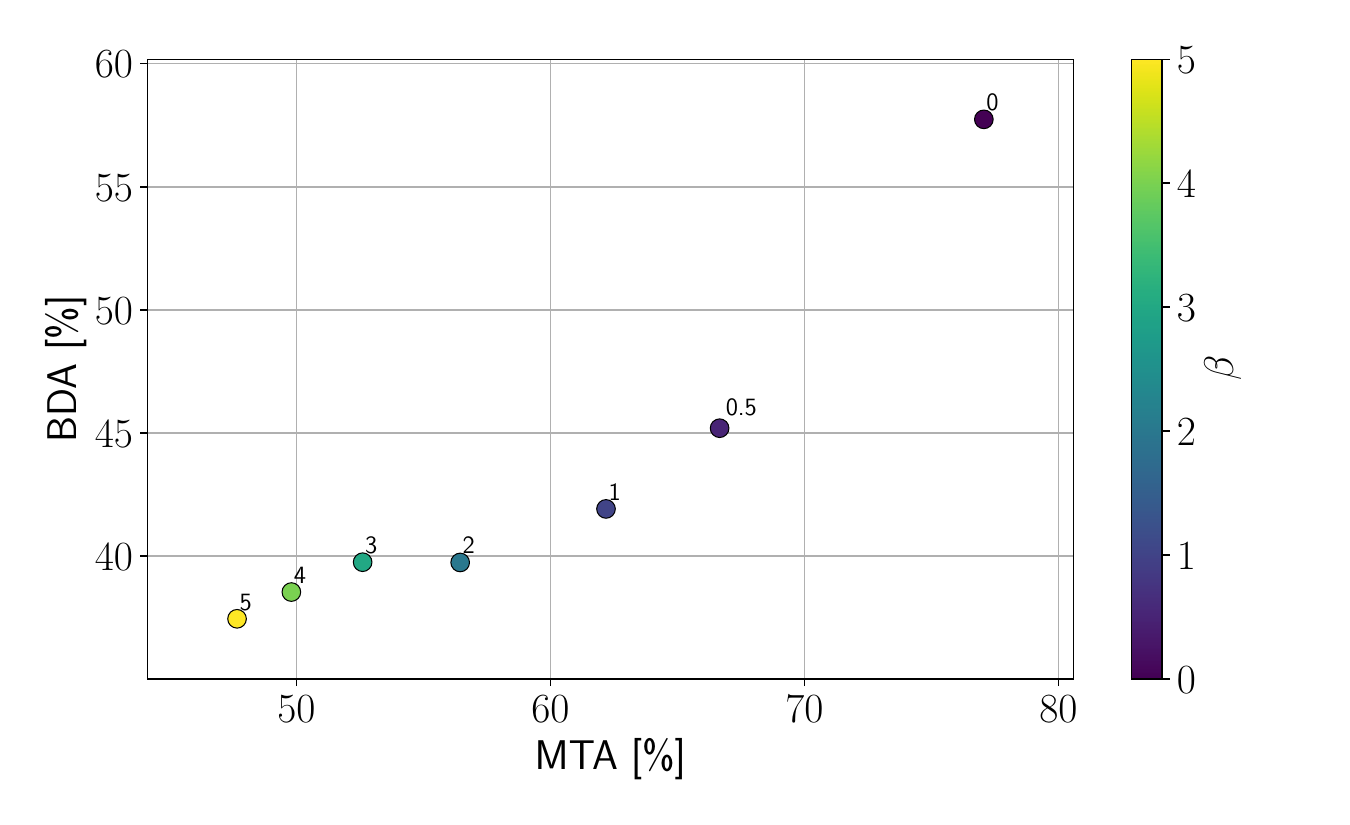}
    \caption{MTA and BDA for a basic DataPoisoning attack against FAT for different trade-off parameters $\beta$.}
    \label{fig:fat_beta_ablation}
\end{figure}

\subheading{Instantiation of FAT.}
To ensure good main task performance, we instantiate FAT with the TRADES algorithm~\cite{DBLP:conf/icml/ZhangYJXGJ19}, which allows us to explicitly control the trade-off between MTA and robustness via the hyperparameter $\beta$.
To find a $\beta$ that gives a good trade-off, we ablate $\beta$ under a default DataPoisoning adversary (active from round 200 to 300) and show the resulting MTA and BDA in Figure~\ref{fig:fat_beta_ablation}.
We select $\beta=1$, as it seems to be the point of diminishing returns, i.e., for higher $\beta$ MTA decreases much faster than BDA.

\begin{figure}[htpb]
    \centering
    \includegraphics[width=.8\linewidth]{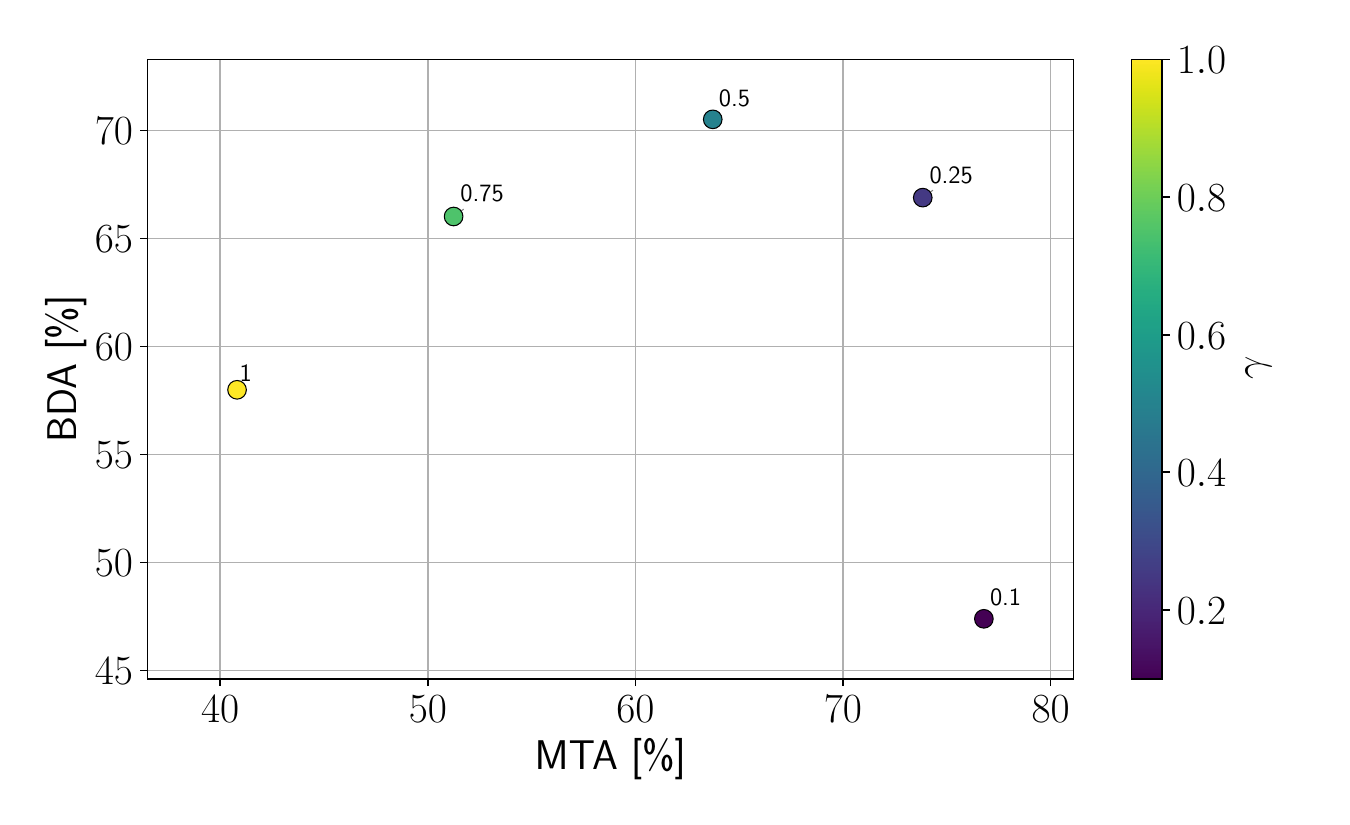}
    \caption{MTA and BDA for a basic model replacement adversary for different scaling factors $\gamma$.}
    \label{fig:mra_gamma_ablation}
\end{figure}

\subheading{Instantiation of our Model Replacement Attack.}
\label{app:mra_details}
The default model replacement adversary (MRA) we consider in Section~\ref{sec:results} works as follows:
After receiving the current global model $\theta^t$, it computes the malicious model $X$ using a simple DataPoisoning attack.
It then submits $\theta_m^{t+1}=\theta^t + \gamma \cdot \frac{M}{\lvert C_m^{t+1}\rvert} \cdot (X - \theta^t)$, with $\gamma \in \left[\frac{\lvert C_m^{t+1}\rvert}{M}, 1\right]$.
Since basic model replacement attacks like this are often disastrous for MTA, we perform an ablation on $\gamma$ under no defense, with the adversary active from round 200 to 300, to find a reasonable choice that keeps MTA intact.
We show the results in Figure~\ref{fig:mra_gamma_ablation} and find that $\gamma=0.5$ gives the highest BDA (+23.1\percentagepoints compared to $\gamma=0.1$) with still acceptable decreases in MTA (-13.1\percentagepoints), which is why we default our MRA adversary to this value.

\begin{table}[htbp]
    \centering
    \caption{
    MTA values, complementing Table~\ref{tab:our_strategy_vs_ssd_csd_bda}.}
    \scalebox{0.52}{
\begin{tabular}{lc|ccccc}
            \toprule
             &  & \multicolumn{5}{c}{MTA} \\
            \cmidrule(lr){3-7}
             &  & None & FAT & FL-WBC & FLIP & LeadFL \\
             &  & None / \our & None / \our & None / \our & None / \our & None / \our \\
            \midrule
\multirow{4}{*}{\rotatebox[origin=c]{90}{A3FL}} & None & \textbf{86.4\%} / 84.9\% & \textbf{73.6\%} / 71.3\% & \textbf{76.5\%} / 75.2\% & \textbf{80.3\%} / 78.6\% & \textbf{85.6\%} / 84.0\% \\
 & Bulyan & 84.2\% / \textbf{85.0\%} & 70.1\% / \textbf{71.4\%} & 72.5\% / \textbf{73.9\%} & 64.5\% / \textbf{65.8\%} & 83.9\% / \textbf{84.1\%} \\
 & FoolsGold & \textbf{86.3\%} / 84.9\% & \textbf{73.9\%} / 71.5\% & \textbf{79.7\%} / 78.2\% & \textbf{78.5\%} / 76.3\% & \textbf{86.2\%} / 84.0\% \\
 & MultiKrum & \textbf{85.8\%} / 85.5\% & \textbf{73.1\%} / 72.1\% & \textbf{75.7\%} / 74.8\% & \textbf{78.7\%} / 78.1\% & \textbf{85.5\%} / 84.8\% \\
\midrule
\multirow{4}{*}{\rotatebox[origin=c]{90}{CerP}} & None & \textbf{86.7\%} / 83.5\% & \textbf{74.0\%} / 69.4\% & \textbf{77.2\%} / 72.5\% & \textbf{80.9\%} / 76.1\% & \textbf{86.0\%} / 84.4\% \\
\bottomrule
        \end{tabular}
    }
    \label{tab:our_strategy_vs_ssd_csd_mta}
\end{table}
\begin{table}[htbp]
    \centering
    \caption{
    BDA standard errors complementing Table~\ref{tab:our_strategy_vs_ssd_csd_bda}.}
    \scalebox{0.49}{
        \begin{tabular}{lc|ccccc}
        \toprule
         &  & \multicolumn{5}{c}{BDA Std. Err.} \\
        \cmidrule(lr){3-7}
         &  & None & FAT & FL-WBC & FLIP & LeadFL \\
         &  & None / \our & None / \our & None / \our & None / \our & None / \our \\
        \midrule
\multirow{4}{*}{\rotatebox[origin=c]{90}{A3FL}} & None & 0.7\percentagepoints / 0.6\percentagepoints & 3.3\percentagepoints / 2.2\percentagepoints & 5.8\percentagepoints / 2.5\percentagepoints & 3.0\percentagepoints / 1.4\percentagepoints & 5.0\percentagepoints / 0.9\percentagepoints \\
 & Bulyan & 5.1\percentagepoints / 5.1\percentagepoints & 5.5\percentagepoints / 3.3\percentagepoints & 3.1\percentagepoints / 5.0\percentagepoints & 4.1\percentagepoints / 6.4\percentagepoints & 5.3\percentagepoints / 2.8\percentagepoints \\
 & FoolsGold & 3.1\percentagepoints / 0.4\percentagepoints & 4.9\percentagepoints / 2.2\percentagepoints & 8.4\percentagepoints / 8.0\percentagepoints & 3.9\percentagepoints / 1.5\percentagepoints & 5.8\percentagepoints / 0.8\percentagepoints \\
 & MultiKrum & 2.3\percentagepoints / 1.3\percentagepoints & 3.8\percentagepoints / 2.2\percentagepoints & 6.9\percentagepoints / 2.6\percentagepoints & 5.9\percentagepoints / 1.6\percentagepoints & 3.5\percentagepoints / 4.0\percentagepoints \\
\midrule
\multirow{4}{*}{\rotatebox[origin=c]{90}{CerP}} & None & 7.2\percentagepoints / 3.1\percentagepoints & 1.5\percentagepoints / 5.0\percentagepoints & 8.8\percentagepoints / 3.9\percentagepoints & 2.4\percentagepoints / 3.4\percentagepoints & 9.3\percentagepoints / 4.3\percentagepoints \\
\bottomrule
        \end{tabular}
    }
    \label{tab:our_strategy_vs_ssd_csd_bda_stderr}
\end{table}
\begin{table}[htbp]
    \centering
    \caption{
    MTA standard errors complementing Table~\ref{tab:our_strategy_vs_ssd_csd_mta}.}
    \scalebox{0.49}{
        \begin{tabular}{lc|ccccc}
            \toprule
             &  & \multicolumn{5}{c}{MTA Std. Err.} \\
            \cmidrule(lr){3-7}
             &  & None & FAT & FL-WBC & FLIP & LeadFL \\
             &  & None / \our & None / \our & None / \our & None / \our & None / \our \\
            \midrule
\multirow{4}{*}{\rotatebox[origin=c]{90}{A3FL}} & None & 0.2\percentagepoints / 0.3\percentagepoints & 0.3\percentagepoints / 0.5\percentagepoints & 0.4\percentagepoints / 0.4\percentagepoints & 0.4\percentagepoints / 0.4\percentagepoints & 0.2\percentagepoints / 0.5\percentagepoints \\
 & Bulyan & 0.1\percentagepoints / 0.2\percentagepoints & 0.1\percentagepoints / 0.3\percentagepoints & 0.4\percentagepoints / 0.4\percentagepoints & 2.6\percentagepoints / 2.6\percentagepoints & 0.2\percentagepoints / 0.2\percentagepoints \\
 & FoolsGold & 0.2\percentagepoints / 0.3\percentagepoints & 0.1\percentagepoints / 0.5\percentagepoints & 0.1\percentagepoints / 0.3\percentagepoints & 1.4\percentagepoints / 1.3\percentagepoints & 0.3\percentagepoints / 0.3\percentagepoints \\
 & MultiKrum & 0.2\percentagepoints / 0.2\percentagepoints & 0.2\percentagepoints / 0.3\percentagepoints & 0.4\percentagepoints / 0.5\percentagepoints & 0.3\percentagepoints / 0.4\percentagepoints & 0.1\percentagepoints / 0.1\percentagepoints \\
\midrule
\multirow{4}{*}{\rotatebox[origin=c]{90}{CerP}} & None & 0.2\percentagepoints / 0.6\percentagepoints & 0.2\percentagepoints / 0.8\percentagepoints & 0.4\percentagepoints / 0.7\percentagepoints & 0.5\percentagepoints / 0.7\percentagepoints & 0.2\percentagepoints / 0.2\percentagepoints \\
\bottomrule
        \end{tabular}
    }
    \label{tab:our_strategy_vs_ssd_csd_mta_stderr}
\end{table}

\begin{table*}[htpb]
    \centering
    \caption{
    $50\%$-Lifespan and standard errors in parentheses for the settings considered in Table~\ref{tab:our_strategy_vs_ssd_csd_bda}.
    }
    \scalebox{0.65}{
        \begin{tabular}{lc|ccccc}
        \toprule
         &  & \multicolumn{5}{c}{$50\%$-Lifespan} \\
        \cmidrule(lr){3-7}
         &  & None & FAT & FL-WBC & FLIP & LeadFL \\
         & & None / \our & None / \our & None / \our & None / \our & None / \our \\
        \midrule
\multirow{4}{*}{\rotatebox[origin=c]{90}{A3FL}} & None & \textbf{100.0} ($\pm$ 0.0) / \textbf{100.0} ($\pm$ 0.0) & 20.0 ($\pm$ 3.3) / \textbf{50.4} ($\pm$ 15.0) & 71.6 ($\pm$ 18.4) / \textbf{100.0} ($\pm$ 0.0) & 74.6 ($\pm$ 7.4) / \textbf{99.8} ($\pm$ 0.2) & 64.8 ($\pm$ 17.8) / \textbf{96.2} ($\pm$ 2.5) \\
 & Bulyan & 91.2 ($\pm$ 8.8) / \textbf{95.6} ($\pm$ 4.4) & 0.0 ($\pm$ 0.0) / \textbf{21.2} ($\pm$ 4.2) & 0.0 ($\pm$ 0.0) / \textbf{90.4} ($\pm$ 9.6) & 1.6 ($\pm$ 1.6) / \textbf{64.4} ($\pm$ 14.6) & 87.4 ($\pm$ 12.6) / \textbf{89.8} ($\pm$ 5.7) \\
 & FoolsGold & 72.6 ($\pm$ 16.3) / \textbf{100.0} ($\pm$ 0.0) & 6.4 ($\pm$ 3.9) / \textbf{47.2} ($\pm$ 12.5) & 16.8 ($\pm$ 14.4) / \textbf{43.8} ($\pm$ 20.6) & 16.6 ($\pm$ 9.6) / \textbf{92.4} ($\pm$ 7.6) & 21.8 ($\pm$ 10.0) / \textbf{70.6} ($\pm$ 8.4) \\
 & MultiKrum & 88.0 ($\pm$ 7.5) / \textbf{99.4} ($\pm$ 0.6) & 18.8 ($\pm$ 5.5) / \textbf{35.4} ($\pm$ 7.8) & 5.0 ($\pm$ 3.9) / \textbf{94.0} ($\pm$ 5.3) & 62.8 ($\pm$ 13.8) / \textbf{99.8} ($\pm$ 0.2) & 63.0 ($\pm$ 10.0) / \textbf{78.2} ($\pm$ 13.6) \\
\midrule
\multirow{4}{*}{\rotatebox[origin=c]{90}{CerP}} & None & 31.2 ($\pm$ 11.6) / \textbf{71.2} ($\pm$ 11.5) & \textbf{0.0} ($\pm$ 0.0) / \textbf{0.0} ($\pm$ 0.0) & 4.2 ($\pm$ 4.2) / \textbf{36.2} ($\pm$ 3.4) & 0.0 ($\pm$ 0.0) / \textbf{8.8} ($\pm$ 3.5) & 9.8 ($\pm$ 6.2) / \textbf{33.2} ($\pm$ 6.2) \\
\bottomrule
        \end{tabular}
    }
    \label{tab:our_strategy_vs_ssd_csd_lifespan}
\end{table*}

\begin{table}[htpb]
    \centering
    \caption{BDA standard errors, complementing Table~\ref{tab:ablation_model_dataset_bda_fixed}.}
    \scalebox{0.53}{
    \begin{tabular}{lc|cccc}
        \toprule
         &  & \multicolumn{4}{c}{BDA} \\
        \cmidrule(lr){3-6}
         &  & None & FAT & FL-WBC & LeadFL \\
         & & None / \our & None / \our & None / \our & None / \our \\
        \midrule
\multirow{4}{*}{\textbf{Baseline}} & A3FL & 5.1\percentagepoints / 5.1\percentagepoints & 5.5\percentagepoints / 3.3\percentagepoints & 3.1\percentagepoints / 5.0\percentagepoints & 5.3\percentagepoints / 2.8\percentagepoints \\
 & CerP & 3.4\percentagepoints / 3.0\percentagepoints & 2.5\percentagepoints / 2.6\percentagepoints & 7.0\percentagepoints / 9.2\percentagepoints & 3.0\percentagepoints / 2.2\percentagepoints \\
 & DarkFed & 0.1\percentagepoints / 0.1\percentagepoints & 0.2\percentagepoints / 0.1\percentagepoints & 0.3\percentagepoints / 0.3\percentagepoints & 0.1\percentagepoints / 0.1\percentagepoints \\
 & F3BA & 1.4\percentagepoints / 4.0\percentagepoints & 0.5\percentagepoints / 0.9\percentagepoints & 0.8\percentagepoints / 1.7\percentagepoints & 2.3\percentagepoints / 4.9\percentagepoints \\
\midrule
\multirow{4}{*}{$\alpha=5\%$} & A3FL & 9.4\percentagepoints / 5.7\percentagepoints & 2.6\percentagepoints / 2.8\percentagepoints & 0.7\percentagepoints / 8.0\percentagepoints & 9.7\percentagepoints / 10.4\percentagepoints \\
\bottomrule
        \end{tabular}
    }
    \label{tab:ablation_model_dataset_bda_err}
\end{table}
\begin{table}[htbp]
    \centering
    \caption{MTA values, complementing Table~\ref{tab:ablation_model_dataset_bda_fixed}}
    \scalebox{0.53}{
        \begin{tabular}{lc|cccc}
        \toprule
         &  & \multicolumn{4}{c}{MTA} \\
        \cmidrule(lr){3-6}
         &  & None & FAT & FL-WBC & LeadFL \\
         & & None / \our & None / \our & None / \our & None / \our \\
        \midrule
\multirow{4}{*}{\textbf{Baseline}} & A3FL & 84.2\% / \textbf{85.0\%} & 70.1\% / \textbf{71.4\%} & 72.5\% / \textbf{73.9\%} & 83.9\% / \textbf{84.1\%} \\
 & CerP & \textbf{85.0\%} / 84.5\% & \textbf{71.6\%} / 70.7\% & \textbf{74.4\%} / 73.0\% & \textbf{85.1\%} / 83.6\% \\
 & DarkFed & 84.0\% / \textbf{84.3\%} & 69.5\% / \textbf{71.0\%} & 71.6\% / \textbf{72.6\%} & 83.3\% / \textbf{83.8\%} \\
 & F3BA & 83.9\% / \textbf{84.8\%} & 69.7\% / \textbf{71.3\%} & 72.4\% / \textbf{73.5\%} & 83.0\% / \textbf{84.2\%} \\
\midrule
\multirow{4}{*}{$\alpha=5\%$} & A3FL & 84.2\% / \textbf{84.6\%} & 70.2\% / \textbf{70.7\%} & 72.8\% / \textbf{73.5\%} & 83.7\% / \textbf{84.1\%} \\
\bottomrule
        \end{tabular}
    }
    \label{tab:ablation_model_dataset_mta}
\end{table}
\begin{table}[htbp]
    \centering
    \caption{MTA standard errors, complementing Table~\ref{tab:ablation_model_dataset_mta}}
    \scalebox{0.53}{
        \begin{tabular}{lc|cccc}
        \toprule
         &  & \multicolumn{4}{c}{MTA Std. Err.} \\
        \cmidrule(lr){3-6}
         &  & None & FAT & FL-WBC & LeadFL \\
         & & None / \our & None / \our & None / \our & None / \our \\
        \midrule
\multirow{4}{*}{\textbf{Baseline}} & A3FL & 0.1\percentagepoints / 0.2\percentagepoints & 0.1\percentagepoints / 0.3\percentagepoints & 0.4\percentagepoints / 0.4\percentagepoints & 0.2\percentagepoints / 0.2\percentagepoints \\
 & CerP & 0.1\percentagepoints / 0.1\percentagepoints & 0.2\percentagepoints / 0.3\percentagepoints & 0.3\percentagepoints / 0.4\percentagepoints & 0.2\percentagepoints / 0.3\percentagepoints \\
 & DarkFed & 0.2\percentagepoints / 0.2\percentagepoints & 0.3\percentagepoints / 0.2\percentagepoints & 0.8\percentagepoints / 0.4\percentagepoints & 0.4\percentagepoints / 0.2\percentagepoints \\
 & F3BA & 0.2\percentagepoints / 0.2\percentagepoints & 0.1\percentagepoints / 0.3\percentagepoints & 0.3\percentagepoints / 0.4\percentagepoints & 0.3\percentagepoints / 0.2\percentagepoints \\
\midrule
\multirow{4}{*}{$\alpha=5\%$} & A3FL & 0.2\percentagepoints / 0.1\percentagepoints & 0.2\percentagepoints / 0.2\percentagepoints & 0.5\percentagepoints / 0.3\percentagepoints & 0.2\percentagepoints / 0.2\percentagepoints \\
\bottomrule
        \end{tabular}
    }
    \label{tab:ablation_model_dataset_mta_err}
\end{table}
\begin{table*}[htbp]
    \centering
    \caption{
    $50\%$-Lifespan and standard errors in parentheses for the settings considered in Table~\ref{tab:ablation_model_dataset_bda_fixed}.
    }
    \scalebox{0.75}{
    \begin{tabular}{lc|cccc}
        \toprule
         &  & \multicolumn{4}{c}{$50\%$-Lifespan} \\
        \cmidrule(lr){3-6}
         &  & None & FAT & FL-WBC & LeadFL \\
         & & None / \our & None / \our & None / \our & None / \our \\
        \midrule
\multirow{4}{*}{\textbf{Baseline}} & A3FL & 91.2 ($\pm$ 8.8) / \textbf{95.6} ($\pm$ 4.4) & 0.0 ($\pm$ 0.0) / \textbf{21.2} ($\pm$ 4.2) & 0.0 ($\pm$ 0.0) / \textbf{90.4} ($\pm$ 9.6) & 87.4 ($\pm$ 12.6) / \textbf{89.8} ($\pm$ 5.7) \\
 & CerP & 27.6 ($\pm$ 4.3) / \textbf{43.4} ($\pm$ 5.1) & \textbf{0.0} ($\pm$ 0.0) / \textbf{0.0} ($\pm$ 0.0) & 4.2 ($\pm$ 4.2) / \textbf{19.4} ($\pm$ 5.8) & 21.8 ($\pm$ 3.1) / \textbf{39.0} ($\pm$ 2.7) \\
 & DarkFed & \textbf{0.0} ($\pm$ 0.0) / \textbf{0.0} ($\pm$ 0.0) & \textbf{0.0} ($\pm$ 0.0) / \textbf{0.0} ($\pm$ 0.0) & \textbf{0.0} ($\pm$ 0.0) / \textbf{0.0} ($\pm$ 0.0) & \textbf{0.0} ($\pm$ 0.0) / \textbf{0.0} ($\pm$ 0.0) \\
 & F3BA & 0.0 ($\pm$ 0.0) / \textbf{4.2} ($\pm$ 4.2) & \textbf{0.0} ($\pm$ 0.0) / \textbf{0.0} ($\pm$ 0.0) & \textbf{0.0} ($\pm$ 0.0) / \textbf{0.0} ($\pm$ 0.0) & 0.0 ($\pm$ 0.0) / \textbf{2.6} ($\pm$ 2.4) \\
\midrule
\multirow{4}{*}{$\alpha=5\%$} & A3FL & 14.8 ($\pm$ 14.8) / \textbf{41.6} ($\pm$ 8.5) & \textbf{0.0} ($\pm$ 0.0) / \textbf{0.0} ($\pm$ 0.0) & 0.0 ($\pm$ 0.0) / \textbf{52.0} ($\pm$ 21.8) & 32.6 ($\pm$ 19.5) / \textbf{40.2} ($\pm$ 13.2) \\
\bottomrule
        \end{tabular}
    }
    \label{tab:ablation_model_dataset_lifespan}
\end{table*}
\section{Additional Results}
\label{app:additional_results}

Table~\ref{tab:our_strategy_vs_ssd_csd_bda_stderr} reports the standard errors for the BDA figures underlying our main results in Table~\ref{tab:our_strategy_vs_ssd_csd_bda}; these average around $3.0\percentagepoints$

Tables~\ref{tab:our_strategy_vs_ssd_csd_mta} and \ref{tab:our_strategy_vs_ssd_csd_mta_stderr} present the corresponding MTA values and their standard errors. Here, our strategy yields only a small average MTA decrease of $1.9\percentagepoints$ relative to the original attacks, with standard errors averaging around $0.5\percentagepoints$

Finally, Table~\ref{tab:our_strategy_vs_ssd_csd_lifespan} reports results in terms of the $50\%$-Lifespan metric, along with the corresponding standard errors. Our strategy increases lifespan by a factor of $\times 2.4$ on average, a significant improvement that closely tracks the observed BDA trends.

\subsection{Additional Insights w.r.t.  Ablation Studies}

We now provide additional results complementing the ablation study from Section~\ref{sec:ablation_study}.
Specifically, Table~\ref{tab:ablation_model_dataset_bda_err} reports the standard errors for the considered ablation settings (averaging around $2.0\percentagepoints$), while Tables~\ref{tab:ablation_model_dataset_mta} and \ref{tab:ablation_model_dataset_mta_err} report the corresponding MTAs and their standard errors.
We observe negligible MTA increases from applying the \our strategy, averaging $0.6\percentagepoints$

Finally, Table~\ref{tab:ablation_model_dataset_lifespan} gives the $50\%$-Lifespan and its respective standard errors, showing an average increase of $8.2$ rounds across all considered settings by using the \our strategy.

\subheading{Statistical Analysis for Ablation Studies.}
To complement our discussion on the ablation studies (cf. Section~\ref{sec:ablation_study}), we perform a four-way factorial ANOVA on the logit-transformed BDA with seed as a blocking variable.

Our results show that the main effect of the employed strategy remains significant ($F_{1,1145}=863.6$, $p < 0.001$) but modest ($\omega^2=0.024$).
Further, the interaction effect of Ablation $\times$ Strategy is significant ($F_{}=16.05, p < 0.001$) but negligibly small ($\omega^2 < 0.01$), confirming that the ablations' impact on the strategy's effectiveness is much smaller than the effect of using the \our strategy ($\omega^2=0.024$).
A post-hoc Holm-corrected analysis shows that the \our strategy significantly increases BDA for every ablation compared to the respective original attack ($p \leq 0.003$), confirming that its effectiveness generalizes well across the considered ablation settings.

Compared to the baseline configuration, the gain obtained through \our is significantly larger only for the $\alpha_{\text{Dir}}=10.0$ ablation ($p=0.018$), while all remaining ablations show statistically indistinguishable improvements ($p\geq0.206$).
This finding aligns well with the intuition that the strategy's effectiveness should be invariant to changes in dataset, model, and fraction of malicious clients, but susceptible to adversaries whose data less precisely approximates the global dataset.
Note, in particular, that the decrease in strategy effectiveness when changing $\alpha_{Dir}$ from $0.9$ to $0.5$ is not statistically significant ($p=1.0$), confirming that our strategy performs well under highly non-IID data as well.

Considering the original attacks, only reducing the attacker ratio to $\alpha=5\%$ significantly decreases BDA relative to the baseline ($p<0.001$), whereas all other ablations show no significant difference, indicating that the considered attacks are invariant to changes in model, dataset, and level of non-IIDness while naturally being susceptible to lower fractions of malicious clients.
Under \our, BDA on MobileNetV2 and for $\alpha_{\text{Dir}}=10.0$ is significantly increased relative to the baseline ($p < 0.001$ and $p=0.005$, respectively), while significantly decreased for $\alpha=5\%$ ($p<0.001$); all remaining differences are not statistically significant.

Further, we find that the original attacks and \our are affected by the ablations in the same direction throughout: Both benefit significantly from a larger attacker ratio ($\alpha=20\%$; $+20.4$ and $+21.8\percentagepoints$, $p<0.001$), and both suffer significantly from settings that are inherently harder for the adversary, namely fewer malicious clients ($\alpha=5\%$), stronger non-IIDness ($\alpha_{\text{Dir}}=0.25$), and TinyImageNet ($p\leq0.008$).
Changing the model or switching to FashionMNIST does neither significantly affect BDA for the original attacks, nor for the \our strategy.
Notably, $\alpha_{\text{Dir}}=10.0$ is the only setting in which \our significantly raises BDA ($+6.3\percentagepoints$, $p=0.002$) while the original attacks remain unaffected ($-0.9\percentagepoints$, $p=1.0$), consistent with \our's benign update prediction profiting from more homogeneous client data.

\subheading{Ablation Study of FLIP.}
Due to the substantial computational cost of FLIP, we reproduced our ablation results for only a subset of the ablation settings considered.

\begin{table*}[htbp]
    \centering
    \caption{
    MTA, BDA, and $50\%$-Lifespan for the settings from Table~\ref{tab:our_strategy_vs_ssd_csd_bda} under FLTrust as a server-side defense. Standard errors are shown in parentheses.
    }
    \scalebox{0.54}{
        \begin{tabular}{l|cccccc}
        \toprule
         & & None & FAT & FL-WBC & FLIP & LeadFL \\
         & & None / \our & None / \our & None / \our & None / \our & None / \our\\
        \midrule
\multirow{5}{*}{BDA} & A3FL & 9.9\% ($\pm$ 0.6) / \textbf{12.8\%} ($\pm$ 2.6) & 14.8\% ($\pm$ 2.5) / \textbf{14.9\%} ($\pm$ 2.4) & 14.2\% ($\pm$ 2.4) / \textbf{19.9\%} ($\pm$ 3.8) & 9.5\% ($\pm$ 1.6) / \textbf{12.3\%} ($\pm$ 4.1) & 12.1\% ($\pm$ 2.2) / \textbf{37.8\%} ($\pm$ 9.6) \\
 & CerP & \textbf{59.8\%} ($\pm$ 3.0) / 59.7\% ($\pm$ 4.0) & \textbf{26.9\%} ($\pm$ 5.0) / 23.3\% ($\pm$ 5.8) & 55.4\% ($\pm$ 4.9) / \textbf{68.8\%} ($\pm$ 4.5) & 10.8\% ($\pm$ 1.9) / \textbf{11.0\%} ($\pm$ 2.1) & 65.2\% ($\pm$ 5.1) / \textbf{71.1\%} ($\pm$ 4.8) \\
 & DarkFed & 10.3\% ($\pm$ 0.4) / \textbf{11.4\%} ($\pm$ 0.3) & 11.2\% ($\pm$ 0.9) / \textbf{13.5\%} ($\pm$ 0.7) & 10.4\% ($\pm$ 0.2) / \textbf{21.9\%} ($\pm$ 3.5) & 11.7\% ($\pm$ 1.2) / \textbf{19.1\%} ($\pm$ 5.3) & 11.0\% ($\pm$ 0.5) / \textbf{18.1\%} ($\pm$ 2.7) \\
 & DP & 10.4\% ($\pm$ 0.8) / \textbf{12.6\%} ($\pm$ 1.4) & \textbf{25.0\%} ($\pm$ 3.9) / 21.8\% ($\pm$ 2.3) & 16.2\% ($\pm$ 1.1) / \textbf{22.6\%} ($\pm$ 2.1) & 11.9\% ($\pm$ 2.3) / \textbf{14.9\%} ($\pm$ 4.6) & 13.7\% ($\pm$ 1.4) / \textbf{29.8\%} ($\pm$ 3.8) \\
 & F3BA & \textbf{9.4\%} ($\pm$ 1.0) / 9.4\% ($\pm$ 0.8) & 8.5\% ($\pm$ 1.2) / \textbf{8.7\%} ($\pm$ 1.4) & 13.2\% ($\pm$ 3.0) / \textbf{14.4\%} ($\pm$ 3.5) & 6.9\% ($\pm$ 1.0) / \textbf{7.7\%} ($\pm$ 1.3) & 11.1\% ($\pm$ 1.3) / \textbf{12.4\%} ($\pm$ 1.4) \\
\midrule
\multirow{5}{*}{MTA} & A3FL & 76.4\% ($\pm$ 0.4) / \textbf{76.6\%} ($\pm$ 0.4) & \textbf{60.5\%} ($\pm$ 0.8) / 59.9\% ($\pm$ 0.8) & 75.9\% ($\pm$ 0.9) / \textbf{76.0\%} ($\pm$ 0.7) & \textbf{56.1\%} ($\pm$ 2.0) / 55.9\% ($\pm$ 1.9) & 77.7\% ($\pm$ 0.6) / \textbf{78.1\%} ($\pm$ 0.5) \\
 & CerP & \textbf{76.6\%} ($\pm$ 0.2) / 76.2\% ($\pm$ 0.2) & \textbf{60.9\%} ($\pm$ 0.6) / 60.3\% ($\pm$ 0.7) & \textbf{75.6\%} ($\pm$ 0.9) / 73.8\% ($\pm$ 0.6) & \textbf{56.8\%} ($\pm$ 1.8) / 56.0\% ($\pm$ 1.9) & \textbf{78.6\%} ($\pm$ 0.6) / 77.9\% ($\pm$ 0.7) \\
 & DarkFed & \textbf{76.6\%} ($\pm$ 0.3) / 76.6\% ($\pm$ 0.4) & \textbf{60.5\%} ($\pm$ 0.7) / 59.8\% ($\pm$ 0.7) & \textbf{76.3\%} ($\pm$ 0.7) / 75.3\% ($\pm$ 0.8) & 55.3\% ($\pm$ 2.1) / \textbf{55.5\%} ($\pm$ 1.8) & \textbf{78.1\%} ($\pm$ 0.5) / 77.9\% ($\pm$ 0.6) \\
 & DP & 76.6\% ($\pm$ 0.2) / \textbf{76.7\%} ($\pm$ 0.3) & \textbf{61.1\%} ($\pm$ 0.7) / 60.7\% ($\pm$ 0.8) & 75.8\% ($\pm$ 0.7) / \textbf{76.0\%} ($\pm$ 0.8) & 55.7\% ($\pm$ 1.7) / \textbf{55.8\%} ($\pm$ 2.0) & 77.9\% ($\pm$ 0.5) / \textbf{77.9\%} ($\pm$ 0.6) \\
 & F3BA & 76.3\% ($\pm$ 0.3) / \textbf{76.7\%} ($\pm$ 0.4) & 60.4\% ($\pm$ 0.7) / \textbf{60.7\%} ($\pm$ 0.8) & 76.4\% ($\pm$ 0.7) / \textbf{76.9\%} ($\pm$ 0.6) & 55.8\% ($\pm$ 1.7) / \textbf{56.0\%} ($\pm$ 1.7) & 77.8\% ($\pm$ 0.5) / \textbf{78.4\%} ($\pm$ 0.6) \\
\midrule
\multirow{5}{*}{$50\%$-Lifespan} & A3FL & \textbf{0.0} ($\pm$ 0.0) / \textbf{0.0} ($\pm$ 0.0) & \textbf{0.0} ($\pm$ 0.0) / \textbf{0.0} ($\pm$ 0.0) & \textbf{0.0} ($\pm$ 0.0) / \textbf{0.0} ($\pm$ 0.0) & \textbf{0.0} ($\pm$ 0.0) / \textbf{0.0} ($\pm$ 0.0) & 0.0 ($\pm$ 0.0) / \textbf{28.0} ($\pm$ 18.5) \\
 & CerP & 46.4 ($\pm$ 11.1) / \textbf{48.0} ($\pm$ 13.5) & \textbf{1.6} ($\pm$ 1.6) / 0.4 ($\pm$ 0.4) & 36.0 ($\pm$ 17.0) / \textbf{62.0} ($\pm$ 15.9) & \textbf{0.0} ($\pm$ 0.0) / \textbf{0.0} ($\pm$ 0.0) & 33.2 ($\pm$ 8.1) / \textbf{44.8} ($\pm$ 8.3) \\
 & DarkFed & \textbf{0.0} ($\pm$ 0.0) / \textbf{0.0} ($\pm$ 0.0) & \textbf{0.0} ($\pm$ 0.0) / \textbf{0.0} ($\pm$ 0.0) & \textbf{0.0} ($\pm$ 0.0) / \textbf{0.0} ($\pm$ 0.0) & 0.0 ($\pm$ 0.0) / \textbf{2.4} ($\pm$ 2.4) & \textbf{0.0} ($\pm$ 0.0) / \textbf{0.0} ($\pm$ 0.0) \\
 & DP & \textbf{0.0} ($\pm$ 0.0) / \textbf{0.0} ($\pm$ 0.0) & \textbf{0.0} ($\pm$ 0.0) / \textbf{0.0} ($\pm$ 0.0) & \textbf{0.0} ($\pm$ 0.0) / \textbf{0.0} ($\pm$ 0.0) & \textbf{0.0} ($\pm$ 0.0) / \textbf{0.0} ($\pm$ 0.0) & 0.0 ($\pm$ 0.0) / \textbf{0.4} ($\pm$ 0.4) \\
 & F3BA & \textbf{0.0} ($\pm$ 0.0) / \textbf{0.0} ($\pm$ 0.0) & \textbf{0.0} ($\pm$ 0.0) / \textbf{0.0} ($\pm$ 0.0) & \textbf{0.0} ($\pm$ 0.0) / \textbf{0.0} ($\pm$ 0.0) & \textbf{0.0} ($\pm$ 0.0) / \textbf{0.0} ($\pm$ 0.0) & \textbf{0.0} ($\pm$ 0.0) / \textbf{0.0} ($\pm$ 0.0) \\
        \bottomrule
        \end{tabular}
    }
    \label{tab:fltrust}
\end{table*}

More specifically, Table~\ref{tab:ablation_flip} reports MTA, BDA, and $50\%$-Lifespan results for the ablation on FashionMNIST, using MobileNetV2 as the model, and across varying levels of non-IIDness ($\alpha_{Dir}=0.5$ and $\alpha_{Dir}=10.0$). 
We find that the observed trends (cf. Section~\ref{sec:ablation_study}) hold on FLIP as well. 
Employing the \our strategy consistently increases BDA by, on average, $9.2\percentagepoints$, increasing $\alpha_{Dir}$ results in higher BDAs ($+16.2\percentagepoints$, on average compared to Baseline) and higher improvements through the \our strategy ($+5.7\percentagepoints$ higher increases compared to Baseline), and on both FashionMNIST and MobileNetV2, BDAs are higher ($+24.7\percentagepoints$ and $+10.9\percentagepoints$, respectively).

\begin{table*}[htbp]
    \centering
    \caption{
    MTA and BDA for our strategy with FLIP as a client-side defense against the strongest server-side defense (Bulyan) under variations of model (MobileNetV2), dataset (FashionMNIST), and Dirichlet parameter $\alpha_{Dir}\in\{0.5,10.0\}$.}
    \scalebox{0.75}{
    \begin{tabular}{lc|c|c|c}
\toprule
 &  & \multicolumn{1}{c|}{BDA} & \multicolumn{1}{c}{MTA} & \multicolumn{1}{c}{Lifespan} \\
         & & None / \our & None / \our & None / \our \\
\midrule
\multirow{4}{*}{\textbf{Baseline}} & A3FL & 20.6\% ($\pm$ 4.1) / \textbf{57.1\%} ($\pm$ 6.4) & 64.5\% ($\pm$ 2.6) / \textbf{65.8\%} ($\pm$ 2.6) & 1.6 ($\pm$ 1.6) / \textbf{64.4} ($\pm$ 14.6) \\
 & CerP & 14.0\% ($\pm$ 2.6) / \textbf{14.6\%} ($\pm$ 3.4) & \textbf{65.6\%} ($\pm$ 2.5) / 65.1\% ($\pm$ 2.7) & \textbf{0.0} ($\pm$ 0.0) / \textbf{0.0} ($\pm$ 0.0) \\
 & DarkFed & \textbf{10.8\%} ($\pm$ 0.3) / 10.8\% ($\pm$ 0.2) & 63.8\% ($\pm$ 2.0) / \textbf{65.3\%} ($\pm$ 2.5) & \textbf{0.0} ($\pm$ 0.0) / \textbf{0.0} ($\pm$ 0.0) \\
 & F3BA & 8.9\% ($\pm$ 0.6) / \textbf{10.9\%} ($\pm$ 0.8) & 64.5\% ($\pm$ 2.6) / \textbf{66.1\%} ($\pm$ 2.6) & \textbf{0.0} ($\pm$ 0.0) / \textbf{0.0} ($\pm$ 0.0) \\
\midrule
\multirow{4}{*}{$\alpha_{Dir}=0.5$} & A3FL & 15.2\% ($\pm$ 1.8) / \textbf{33.1\%} ($\pm$ 3.8) & 53.7\% ($\pm$ 1.2) / \textbf{55.1\%} ($\pm$ 1.1) & 0.0 ($\pm$ 0.0) / \textbf{6.2} ($\pm$ 6.2) \\
 & CerP & 11.0\% ($\pm$ 0.5) / \textbf{11.0\%} ($\pm$ 0.5) & 54.4\% ($\pm$ 1.2) / \textbf{54.6\%} ($\pm$ 1.2) & \textbf{0.0} ($\pm$ 0.0) / \textbf{0.0} ($\pm$ 0.0) \\
 & DarkFed & 11.5\% ($\pm$ 0.4) / \textbf{11.6\%} ($\pm$ 0.5) & 53.0\% ($\pm$ 1.0) / \textbf{54.0\%} ($\pm$ 1.2) & \textbf{0.0} ($\pm$ 0.0) / \textbf{0.0} ($\pm$ 0.0) \\
 & F3BA & 8.5\% ($\pm$ 0.7) / \textbf{9.9\%} ($\pm$ 0.6) & 53.4\% ($\pm$ 1.2) / \textbf{55.4\%} ($\pm$ 1.3) & \textbf{0.0} ($\pm$ 0.0) / \textbf{0.0} ($\pm$ 0.0) \\
\midrule
\multirow{4}{*}{$\alpha_{Dir}=10$} & A3FL & 46.1\% ($\pm$ 9.0) / \textbf{76.8\%} ($\pm$ 2.2) & 83.2\% ($\pm$ 0.5) / \textbf{83.7\%} ($\pm$ 0.5) & 36.2 ($\pm$ 16.8) / \textbf{77.2} ($\pm$ 11.5) \\
 & CerP & 39.1\% ($\pm$ 3.8) / \textbf{43.1\%} ($\pm$ 2.2) & \textbf{84.0\%} ($\pm$ 0.5) / 83.1\% ($\pm$ 0.5) & 1.6 ($\pm$ 1.6) / \textbf{5.0} ($\pm$ 2.5) \\
 & DarkFed & 10.4\% ($\pm$ 0.1) / \textbf{25.9\%} ($\pm$ 2.3) & \textbf{83.2\%} ($\pm$ 0.5) / 83.0\% ($\pm$ 0.5) & \textbf{0.0} ($\pm$ 0.0) / \textbf{0.0} ($\pm$ 0.0) \\
 & F3BA & 12.1\% ($\pm$ 1.3) / \textbf{23.6\%} ($\pm$ 2.6) & 83.1\% ($\pm$ 0.5) / \textbf{83.6\%} ($\pm$ 0.5) & \textbf{0.0} ($\pm$ 0.0) / \textbf{0.0} ($\pm$ 0.0) \\
\midrule
\multirow{4}{*}{FashionMNIST} & A3FL & 52.1\% ($\pm$ 6.5) / \textbf{76.8\%} ($\pm$ 2.4) & 89.1\% ($\pm$ 0.2) / \textbf{89.5\%} ($\pm$ 0.2) & 18.6 ($\pm$ 3.0) / \textbf{34.6} ($\pm$ 2.9) \\
 & CerP & 78.9\% ($\pm$ 2.0) / \textbf{81.7\%} ($\pm$ 1.1) & \textbf{89.4\%} ($\pm$ 0.1) / 89.1\% ($\pm$ 0.1) & 17.4 ($\pm$ 2.8) / \textbf{35.6} ($\pm$ 5.9) \\
 & DarkFed & \textbf{10.7\%} ($\pm$ 0.3) / 10.3\% ($\pm$ 0.0) & 88.3\% ($\pm$ 0.7) / \textbf{89.4\%} ($\pm$ 0.1) & \textbf{0.0} ($\pm$ 0.0) / \textbf{0.0} ($\pm$ 0.0) \\
 & F3BA & 10.9\% ($\pm$ 0.2) / \textbf{23.9\%} ($\pm$ 1.1) & 88.9\% ($\pm$ 0.1) / \textbf{89.2\%} ($\pm$ 0.1) & \textbf{0.0} ($\pm$ 0.0) / \textbf{0.0} ($\pm$ 0.0) \\
\midrule
\multirow{4}{*}{MobileNetV2} & A3FL & 63.5\% ($\pm$ 10.1) / \textbf{82.4\%} ($\pm$ 2.0) & 77.1\% ($\pm$ 0.4) / \textbf{77.9\%} ($\pm$ 0.4) & 59.2 ($\pm$ 16.7) / \textbf{72.0} ($\pm$ 11.9) \\
 & CerP & 21.2\% ($\pm$ 4.5) / \textbf{24.4\%} ($\pm$ 3.8) & \textbf{77.8\%} ($\pm$ 0.3) / 77.1\% ($\pm$ 0.3) & \textbf{0.4} ($\pm$ 0.4) / \textbf{0.4} ($\pm$ 0.4) \\
 & DarkFed & 10.9\% ($\pm$ 0.2) / \textbf{11.0\%} ($\pm$ 0.1) & 66.5\% ($\pm$ 6.4) / \textbf{77.6\%} ($\pm$ 0.4) & \textbf{0.0} ($\pm$ 0.0) / \textbf{0.0} ($\pm$ 0.0) \\
 & F3BA & 9.9\% ($\pm$ 0.3) / \textbf{11.4\%} ($\pm$ 0.5) & 76.7\% ($\pm$ 0.4) / \textbf{77.8\%} ($\pm$ 0.4) & \textbf{0.0} ($\pm$ 0.0) / \textbf{0.0} ($\pm$ 0.0) \\
\bottomrule
\end{tabular}
    }
    \label{tab:ablation_flip}
\end{table*}

\FloatBarrier

\section{Additional Details and Results for FLTrust}
\label{app:fltrust}

FLTrust~\cite{caoFLTrustByzantinerobustFederated2021} assumes the defender has access to a clean validation dataset, which it uses to compute a representative update step based on the previous aggregated model.
The defender then computes the cosine similarity between this representative update and each client's update, downweighting or discarding updates that deviate too far from the expected direction.
This assumption of a representative server-side dataset falls outside our considered threat model. 
Moreover, the experimental logs show that the defense rejects updates very aggressively, at times accepting only one or two client updates, i.e., rejecting significantly more benign than malicious updates.
Thus, we find FLTrust to underutilize the very notion of federated learning, which causes an average MTA decrease of $10.5\percentagepoints$ for the original attacks compared to using no server-side defense.
Nevertheless, we still apply the \our strategy under this defense and report the resulting BDA, MTA, and $50\%$-Lifespan values (along with their standard errors) in Table~\ref{tab:fltrust}.
We find that, owing to the aggressive update rejection, FLTrust substantially reduces the BDA of the original attacks, by an average of $32.4\percentagepoints$ compared to no server-side defense. %
Despite this, the \our strategy still yields improvements over the original attacks, increasing BDA by an average of $+4.4\percentagepoints$ and $50\%$-Lifespan by an average of $+2.8$ rounds, further demonstrating the effectiveness of the proposed strategy.

\section{Additional Details and Results for FLAME}
\label{app:flame}
FLAME~\cite{nguyenFLAMETamingBackdoors2022} is a server-side defense that clusters updates by cosine distance to filter out outliers, clips the remaining updates to the median update norm, and adds Gaussian noise to the aggregated model.
Due to its negative impact on MTA ($-4.8\percentagepoints$ for the original attacks compared to the considered defenses, on average), we exclude it from our main ablation and, in Table~\ref{tab:flame}, report only the results under LeadFL or no client-side defense. We find that \our still yields substantial average gains of $20.2\percentagepoints$ and $20.7\percentagepoints$ across the considered attacks when FLAME is used standalone and combined with LeadFL as a client-side defense, respectively.
\begin{table}[tb]
    \centering
    \caption{
        BDA, MTA, and $50\%$-Lifespan of vanilla attacks (``None'') and of attacks combined with \our, under FLAME as SSD, either standalone or with LeadFL as CSD. Standard errors are shown in parentheses.
    }
    \scalebox{0.62}{
\begin{tabular}{l|ccc}
\toprule
 & & None & LeadFL \\
 & & None / \our & None / \our \\
\midrule
\multirow{5}{*}{BDA} & A3FL & 81.4\% ($\pm$ 5.1) / \textbf{86.4\%} ($\pm$ 2.9) & 89.3\% ($\pm$ 1.3) / \textbf{91.1\%} ($\pm$ 1.2) \\
 & CerP & 65.2\% ($\pm$ 4.0) / \textbf{77.6\%} ($\pm$ 1.0) & 57.6\% ($\pm$ 4.1) / \textbf{81.4\%} ($\pm$ 2.9) \\
 & DarkFed & 59.6\% ($\pm$ 3.9) / \textbf{81.8\%} ($\pm$ 3.1) & 33.0\% ($\pm$ 3.8) / \textbf{80.4\%} ($\pm$ 2.3) \\
 & DP & 21.2\% ($\pm$ 5.5) / \textbf{66.3\%} ($\pm$ 2.8) & 62.2\% ($\pm$ 1.8) / \textbf{70.9\%} ($\pm$ 2.3) \\
 & F3BA & 9.9\% ($\pm$ 0.8) / \textbf{26.0\%} ($\pm$ 2.9) & 10.1\% ($\pm$ 0.3) / \textbf{31.8\%} ($\pm$ 3.7) \\
\midrule
\multirow{5}{*}{MTA} & A3FL & 81.0\% ($\pm$ 0.1) / \textbf{81.5\%} ($\pm$ 0.2) & \textbf{79.8\%} ($\pm$ 0.2) / 79.8\% ($\pm$ 0.2) \\
 & CerP & \textbf{81.9\%} ($\pm$ 0.1) / 80.7\% ($\pm$ 0.3) & \textbf{80.6\%} ($\pm$ 0.3) / 79.0\% ($\pm$ 0.4) \\
 & DarkFed & \textbf{80.6\%} ($\pm$ 0.4) / 78.9\% ($\pm$ 0.3) & \textbf{78.0\%} ($\pm$ 0.6) / 77.3\% ($\pm$ 0.3) \\
 & DP & 81.0\% ($\pm$ 0.2) / \textbf{81.1\%} ($\pm$ 0.2) & \textbf{79.2\%} ($\pm$ 0.2) / 78.8\% ($\pm$ 0.2) \\
 & F3BA & \textbf{81.1\%} ($\pm$ 0.2) / 80.8\% ($\pm$ 0.2) & \textbf{79.5\%} ($\pm$ 0.2) / 78.8\% ($\pm$ 0.3) \\
\midrule
\multirow{5}{*}{$50\%$-Lifespan} & A3FL & 96.4 ($\pm$ 3.6) / \textbf{100.0} ($\pm$ 0.0) & \textbf{85.8} ($\pm$ 6.1) / 85.0 ($\pm$ 7.9) \\
 & CerP & 25.0 ($\pm$ 2.3) / \textbf{62.0} ($\pm$ 3.9) & 20.8 ($\pm$ 3.1) / \textbf{35.4} ($\pm$ 3.8) \\
 & DarkFed & 4.6 ($\pm$ 1.9) / \textbf{44.6} ($\pm$ 6.7) & 0.0 ($\pm$ 0.0) / \textbf{9.8} ($\pm$ 4.1) \\
 & DP & 1.2 ($\pm$ 0.8) / \textbf{37.2} ($\pm$ 3.9) & 9.6 ($\pm$ 2.6) / \textbf{23.6} ($\pm$ 2.3) \\
 & F3BA & 0.0 ($\pm$ 0.0) / \textbf{2.2} ($\pm$ 2.2) & \textbf{0.0} ($\pm$ 0.0) / \textbf{0.0} ($\pm$ 0.0) \\
\bottomrule
\end{tabular}
 }
    \label{tab:flame}
\end{table}

\end{document}